\documentclass[a4paper,12pt]{article}
\usepackage[T1]{fontenc}
\usepackage{lmodern}
\usepackage[a4paper,textwidth=154mm,textheight=249mm,centering,headheight=16pt,headsep=6mm,footskip=11mm]{geometry}
\usepackage{amsmath,amssymb,booktabs,array,longtable,tabularx}
\usepackage[numbers,sort&compress]{natbib}
\usepackage{graphicx,xcolor,caption,ragged2e,fancyhdr}
\usepackage{etoolbox,hyperref}
\definecolor{ink}{HTML}{174965}
\hypersetup{colorlinks=true,urlcolor=ink,linkcolor=ink,citecolor=ink,
pdftitle={MicroSegAPT: multiscale, multitask atom-wise segmentation of precipitates, chemical order, and solute clusters in atom probe tomography},pdfauthor={Mehrpad Monajem, Benedict Ott, Erik G\"obel, Jan Vollh\"uter, Patrick Ortner and Peter Felfer}}
\AtBeginEnvironment{tabular}{\fontsize{8}{10}\selectfont}
\newcommand{\ack}[1]{\section*{Acknowledgments}#1}
\newcommand{\data}[1]{\section*{Data availability}#1}
\newcommand{\roles}[1]{\section*{Author contributions}#1}
\newcommand{\suppdata}[1]{\section*{Supplementary data}#1}
\newcommand{\paperTitle}{MicroSegAPT: multiscale, multitask atom-wise segmentation of precipitates, chemical order, and solute clusters in atom probe tomography}
\begin{document}
\thispagestyle{plain}
{\noindent\raggedright\sffamily\bfseries\fontsize{18}{22}\selectfont\paperTitle\par}
\vspace{4mm}
{\noindent\raggedright\large Mehrpad Monajem$^{1}$, Benedict Ott$^{1}$, Erik G\"obel$^{1}$, Jan Vollh\"uter$^{1}$, Patrick Ortner$^{1}$ and Peter Felfer$^{1,*}$\par}
\vspace{2mm}
{\noindent\raggedright\small $^1$Institute of General Materials Properties, Department of Materials Science and Engineering,\\Friedrich-Alexander-Universit\"at Erlangen--N\"urnberg, Martensstr.~5, 91058 Erlangen,~Germany\par\smallskip\noindent $^*$Corresponding author: Peter Felfer.\quad\textbf{E-mail:} \href{mailto:peter.felfer@fau.de}{peter.felfer@fau.de}\par}
\vspace{4mm}
\hrule
\medskip
{\noindent\sffamily\bfseries Abstract\par}
\smallskip

\justifying\noindent
Identifying precipitates, chemically ordered regions and solute clusters in atom probe tomography typically requires manual ranging and analysis parameters tailored to the alloy. We present MicroSegAPT, a multiscale neural network that uses reconstructed ion positions and the calibrated mass spectrum to locate and segment these microstructural features. It assigns both solute and matrix-forming ions to precipitates without a range file or a predefined solute list. On a development benchmark of 13 simulated specimens, the reference model gave higher \(F_1\) scores than three conventional methods on every specimen. Mean \(F_1\) was 0.876 for two-phase and 0.783 for three-phase simulations. The model recovered Ni nearly as well as Al and Ti in two-phase specimens. In three-phase specimens, recovery was lower for \(\gamma^{\prime\prime}\) after simulated field evaporation. It also outperformed the tested methods for ordering and clustering on separate benchmarks. In experimental Al-, Ni- and Co-based alloys, the predicted regions showed the expected solute partitioning. In ten Ni-alloy reconstructions from nine acquisitions with precipitates, Dice coefficients of 0.83--0.91 measured agreement with iso-concentration analysis.
\par\medskip
{\noindent\small\textbf{Keywords:} atom probe tomography, semantic segmentation, point-cloud deep learning, precipitates, chemical ordering, solute clusters, synthetic supervision\par}
\medskip\hrule

\section{Introduction}
Precipitates, chemically ordered domains and solute clusters govern the strength, creep resistance and thermal stability of structural alloys such as Ni-based superalloys~\cite{reed2008superalloys}. Atom probe tomography (APT) resolves these features by measuring the three-dimensional distribution of elements at near-atomic resolution~\cite{muller1968atomprobe,gault2021primer}, as in studies of early $\gamma'$ precipitation and boundary-specific segregation~\cite{chambreland1988precipitation,zhou2016segregation}. A 3D reconstruction, however, is not yet a microstructure map: quantifying individual precipitates requires a criterion for assigning ions to them. Detection losses, trajectory aberrations, local magnification and ranging ambiguities distort the neighborhoods on which this assignment relies~\cite{miller1991local,vurpillot2000spatial,marquis2008chromatic}, and errors propagate directly into reported compositions and number densities.

Established workflows rely on iso-concentration surfaces based on the marching cubes algorithm~\cite{lorensen1987marching}, proximity histograms~\cite{hellman2000efficacious}, maximum-separation cluster finding and Voronoi or Delaunay tessellations~\cite{vaumousse2003procedure,hyde2011sensitivity,lefebvre2011delaunay,felfer2015voronoi}. Statistical and unsupervised methods reduce the dependence on a single cutoff. Gaussian mixture models (GMMs) partition composition space, density-based algorithms such as DBSCAN, HDBSCAN and OPTICS isolate density-connected populations, and CompositionSpace combines both~\cite{zelenty2017detecting,ester1996density,ghamarian2019hierarchical,ankerst1999optics,mcinnes2017hdbscan,saxena2023machine}. However, all of these methods still depend on voxel sizes, thresholds, neighbor distances, minimum cluster sizes or envelopes chosen for each material and feature. Most are also solute-centered and require an extra rule to decide which matrix-forming atoms, such as Ni in $\gamma'$, belong to a feature.

In addition, these workflows start from ranged data. A range file prepared for each acquisition assigns elements to mass-to-charge windows, leaving ions outside those windows or inside overlapping peaks with no or ambiguous chemistry~\cite{gault2021primer}. Several methods automate peak identification itself: guided labeling proposes candidate ions from isotopic abundances~\cite{haley2015guided}, a Bayesian method identifies and deconvolves peaks~\cite{mikhalychev2020bayesian}, and a learned classifier recognizes the isotope patterns of atomic and molecular ions~\cite{wei2021machine}. However, these tools label a spectrum for composition analysis and are not coupled to a segmentation model.

Machine learning increasingly automates these analyses~\cite{li2026mlapt}. AtomNet applies PointNet-based point-cloud learning to recognize chemical ordering, including L1$_2$ nanoprecipitates~\cite{yu2024atomnet,qi2017pointnet}. HiPerClust estimates solute-cluster counts from two-dimensional projections with transfer-learned convolutional networks to guide spatial clustering~\cite{tang2026hiperclust}. Meanwhile, an APT adaptation of the anomaly detector LUNAR scores solute clusters~\cite{stroud2024testing}, and deep edge detection locates phase interfaces~\cite{madireddy2019phase}. Each method targets one feature type, mostly from the solute perspective and from ranged elemental identities. Differences in data, targets and selection protocols also make published scores hard to compare.

Here we introduce MicroSegAPT to identify whole precipitate regions, including matrix-forming ions, directly from reconstructed positions and the calibrated mass spectrum. We infer chemical features from isotope patterns and use the local composition to resolve shared peaks. Point attention and a multiscale voxel grid then combine information from neighboring ions. We train on paired clean and degraded synthetic structures in which every constituent of a precipitate is labeled.

Throughout, `phase' denotes membership in the prescribed precipitate/matrix partition. Ordering, clustering and phase boundaries are overlapping attributes. For example, an ion in a $\gamma'$ precipitate may also belong to an L1$_2$-ordered region. We evaluate the predictions on simulations and synthetic benchmarks (section~\ref{sec:evaluation}). For experimental data, we examine morphology, chemical partitioning and agreement with iso-concentration surfaces (sections~\ref{sec:experimental} and~\ref{sec:iso}).

\section{Methods}
\subsection{Model inputs and architecture}
For each ion, MicroSegAPT takes the reconstructed position and the mass-to-charge ratio, while its chemical identity is estimated from the specimen's mass spectrum (section~\ref{sec:rangefree}). We describe each element by ten fixed physical attributes standardized with fixed statistics of the periodic table: Pauling electronegativity, empirical atomic radius, number of valence electrons, first ionization energy, electron affinity, molar volume, group, period, block and atomic mass. Each ion receives the attributes of the elements that explain its mass peak, weighted by their local probability. Together with the explained fraction of the peak and a scaled logarithm of the mass-to-charge ratio, this forms 12 input features. Because elements are represented by physical attributes rather than material-specific labels, one model applies across alloy systems.

\begin{figure}[tbp]
\centering
\includegraphics{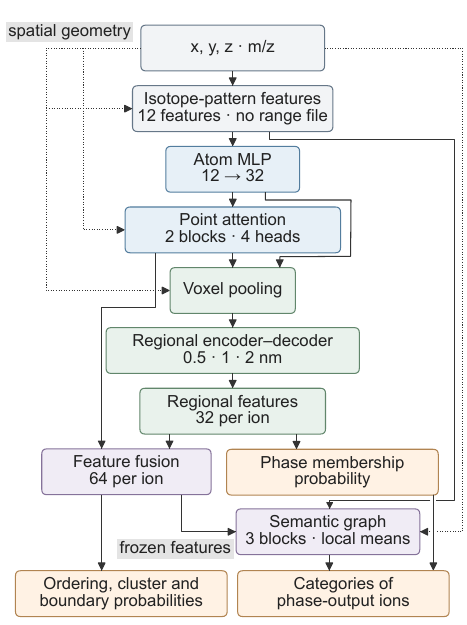}
\caption{Architecture of MicroSegAPT. Dotted arrows mark the reconstructed coordinates; the semantic companion (bottom right) is trained afterwards on frozen features and classifies ions within the predicted precipitates.}
\label{fig:architecture}
\end{figure}

Figure~\ref{fig:architecture} shows the architecture. A multilayer perceptron maps the input features to 32 channels, followed by two point-attention blocks that exchange information between neighboring ions. Within 2~nm windows, ions are ordered along a Morton curve and grouped into patches of at most 64 ions. The second block shifts these windows by 1~nm, similar to serialized point transformers and shifted-window attention~\cite{wu2024ptv3,liu2021swin}. With four heads per block, every ion attends to at most 63 others per block rather than to a fixed number of nearest neighbors.

In parallel, all ions are pooled into occupied 0.5~nm voxels whose features combine the mean atomic embedding, its difference from a specimen-level chemical summary, the occupancy and the pooled attention features. A sparse three-level encoder--decoder with skip connections, analogous to a U-Net~\cite{ronneberger2015unet}, processes these voxels at 0.5, 1 and 2~nm and returns a regional feature to every ion. Within the binary network, the reconstructed coordinates enter only through the attention windows and the voxel grid (dotted arrows in figure~\ref{fig:architecture}), although the local unmixing of the spectrum and the semantic companion also use them to form neighborhoods.

Four independent sigmoid outputs allow the labels to overlap. The phase head assigns the same phase probability to all ions in a 0.5~nm voxel. It reads only the 32-channel regional feature (section~\ref{sec:ablation}). The ordering, cluster and boundary heads read 64 fused atomic and regional channels. The boundary target comprises ions within 0.4~nm of a prescribed phase interface. The binary network has 53\,452 parameters, including a cluster embedding used only during training. A separately trained semantic companion assigns region categories (section~\ref{sec:companion}).

\subsection{Chemical input without ranging}\label{sec:rangefree}
A range file assigns elements to ions that fall into manually chosen mass-to-charge windows. Here we estimate chemical features directly from each specimen's calibrated mass spectrum in four steps, without altering the network architecture: (1) element-agnostic peak detection on the mass-to-charge histogram, (2) global identification of elemental isotope patterns (charge states $1+$ to $3+$) by hierarchical cosine-similarity matching pursuit together with a joint non-negative least-squares pattern check against rival charge states, (3) local expectation--maximization unmixing of shared peaks across adaptive spatial neighborhoods of about 300 ions so species proportions can differ between phases, and (4) conversion to the twelve input features. Full equations, tolerances and stopping criteria are given in Supplementary section~S1.

For each peak $p$, the global and local fits yield the explained fraction $f_p\in[0,1]$, the two candidates $c_1$ and $c_2$ with the largest contributions, and the local probability $\pi_{vp}$ of $c_1$ in neighborhood $v$ (at least 0.98 for unshared peaks). With $\mathbf{d}_c$ denoting the ten tabulated physical attributes of the element of candidate $c$, an ion $i$ in peak $p$ and block $v$ receives
\begin{equation}
\mathbf{t}_i=\Big[f_p\big(\pi_{vp}\,\mathbf{d}_{c_1}+(1-\pi_{vp})\,\mathbf{d}_{c_2}\big),\;f_p,\;\log(1+\max(m_i,0))/6\Big],
\label{eq:tokens}
\end{equation}
where $m_i$ is the mass-to-charge ratio of the ion. Here, $f_p$ replaces the binary ``ranged'' flag of a range file. Detected events whose peak is less than half explained by the identified patterns, including events outside every peak such as detector background, carry no usable chemistry; they are removed before inference, and each receives the prediction of its nearest retained ion.

This procedure relies on isotope masses and natural abundances only. Molecular ions are not modeled, so their peaks remain unexplained or are assigned to an element with a coinciding pattern. On the simulated specimens, the dominant identified element matches the true species for 96.5--98.7\% of ions with known identities, with Nb as the main exception (40--43\% in the three-phase simulations, where its charge states overlap peaks of other elements). Across the eleven experimental Ni-alloy 3D reconstructions, the dominant element matches the range file for 96--99\% of ranged ions (Supplementary section~S12). Peak identification is therefore not a substitute for ranging when quantitative compositions are needed. Its role here is to provide chemical features sufficient for segmentation, which we test in section~\ref{sec:input} using true identities as a control.

\subsection{Training data and supervision}
The binary model was trained on 1\,052 atomic point clouds: 984 synthetic,
28 from AtomNet, and 40 from HiPerClust. The AtomNet and HiPerClust
point clouds were drawn from the training
partitions defined here for these corpora~\cite{yu2024atomnet,tang2026hiperclust} (Supplementary section~S3). The synthetic bank places prescribed compositions and ordered or disordered lattices in compact, plate-like and elongated regions and pairs each clean structure with a degraded observation of the same atoms. Degradation combines detection loss, positional noise, anisotropic reconstruction distortion, an approximation of local magnification, composition variation and background ions, with all targets kept aligned to the observed ions. These fast perturbations are cruder than a field-evaporation simulation, which is therefore reserved for testing. Source and geometry groups are separated across splits, and missing labels are masked (Supplementary sections~S2 and S3). The 41 synthetic families comprise sixteen generic families of precipitates, solute clusters and segregation at dislocations and grain boundaries, two $\gamma/\gamma'/\gamma''$ families, ten Ni--Co and four Co-rich $\gamma/\gamma'$ families, four b.c.c.\ and one h.c.p.\ two-phase family, two NiAl--Cr(Mo) two-phase families, and two Al--Mg--Si families with solute clusters and needle-shaped precipitates.

MicroSegAPT is trained in three stages. The first two use the supplied species identities: 6\,400 updates from random weights and 6\,400 further updates with replay of cluster-containing records. The third continues for 102\,400 updates with mixed input: each training crop receives the supplied identities with probability 0.5 and the spectrum-derived features otherwise, whereas validation always uses the spectrum-derived features. Synthetic and benchmark records carry no measured spectrum. Each therefore receives a spectrum synthesized from its species at instrument resolution (natural isotope abundances, charge states at 35~V\,nm$^{-1}$, peaks 0.03~Da wide and 10\% thermal tails). The broad peaks of the degraded bank views were not used for this purpose (Supplementary section~S12).

Each head is trained with weighted binary cross-entropy and a soft-Dice term (weight 0.25). Every constituent of a precipitate, including matrix-forming Ni, is a positive phase target, and capped inverse-frequency weights balance the constituent elements. Only the solute ions of a solute cluster are positive cluster targets; solute ions inside precipitates are cluster negatives, and cluster membership is masked for groups with fewer than five observed solute ions. The boundary loss has weight 0.25, and a phase-consistency and a cluster-embedding term have weight 0.05 each (Supplementary section~S2). Neither the peak identification nor the network uses rules specific to a material, specimen, element or tip position.

\subsection{Semantic companion}\label{sec:companion}
The semantic companion is a separate classifier trained on the frozen binary model, with the same spectrum-derived input, on the synthetic families that carry category labels. Three local graph blocks (width 64, up to sixteen neighbors within 2~nm) combine the model's 64-channel features with the input features and with their means over cubes of 2.1 and 4.2~nm edge, taken relative to the mean of the context. Separate heads predict an auxiliary foreground probability $p_i$ and category scores $\mathbf q_i$.
The provisional category map uses the binary phase output $s_i$ with threshold $t_{\rm phase}$:
\begin{equation}
c_i=\mathrm{matrix}\ \ \mathrm{if}\ s_i<t_{\rm phase},\qquad c_i=\arg\max_c\,\mathrm{softmax}(\mathbf q_i)_c\ \ \mathrm{otherwise}.
\label{eq:semantic}
\end{equation}
Isolated labels in experimental maps prompted a local check. We retained a label if its softmax probability was at least 0.50 and four or more of the eight nearest other precipitate ions within 1~nm shared it. Four votes were required even with fewer neighbors. Otherwise the ion remained in the precipitate mask as unclassified. We chose the thresholds on validation data (Supplementary section~S8).
The six training categories ($\beta$ label for Ti--Al--V, composition cluster, dual phase, $\gamma''$, $\gamma'$ and L1$_2$) mix phase names, ordering and morphology. Phase identification requires independent chemical or crystallographic evidence.

\subsection{Evaluation protocol}\label{sec:evaluation}
\emph{Evaluation data.} We inspected thirteen complete TAPSim~\cite{oberdorfer2013full} simulations during development and excluded them from training, checkpoint selection and threshold calibration. This benchmark comprises ten two-phase specimens ($\gamma'$ in $\gamma$, Nimonic~90-inspired compositions; 0.20--1.66 million ions, 1.7--28.5\% precipitate ions) and three three-phase specimens ($\gamma'$ and $\gamma''$ in $\gamma$, Alloy~718-inspired; 0.51--1.59 million ions, 0.8--1.0\% precipitate ions).

In the simulation input, the evaporation field is assigned by phase rather than by element: every species of the $\gamma$ matrix evaporates at 35~V\,nm$^{-1}$, the constituents of $\gamma'$ (Ni, Al and Ti) at 40~V\,nm$^{-1}$ and, in the three-phase specimens, the constituents of $\gamma''$ (Ni and Nb) at 45~V\,nm$^{-1}$. The precipitates are therefore high-field phases, with field ratios of 1.14 and 1.29 to the matrix. Nine specimens are reconstructions of simulated field evaporation, while the other four are undistorted input structures, two of which share one single-crystal structure with a diffuse and a sharp $\gamma/\gamma'$ interface (Supplementary section~S3).

We evaluate ordering and clustering on the complete test partitions defined here (Supplementary section~S3) of the AtomNet (8 specimens) and HiPerClust (20 Cr-solute clouds) corpora~\cite{yu2024atomnet,tang2026hiperclust}, and the boundary output on fixed synthetic test crops (745\,640 supervised ions). Because none of these datasets contain a measured mass spectrum, a spectrum is synthesized once for each specimen from its true species as in training. The model receives only the positions and this spectrum, while the true identities are used for scoring.

\emph{Selection and baselines.} We used a regional phase head with constituent weighting to favor recovery of precipitate ions from species abundant in the matrix. For each of three training runs, we selected the checkpoint and four thresholds on validation data and kept them fixed across materials. Seed~17 gave the highest validation score among these runs (Supplementary section~S2). We use this run and its companion as the reference. The second-stage checkpoints serve as controls with supplied species identities (section~\ref{sec:input}).

The three classical baselines receive the true species of every simulated ion. We fitted a GMM to voxel compositions, treating the largest component as matrix, and tested it with and without spatial DBSCAN filtering~\cite{zelenty2017detecting,ester1996density}. The tessellation search of Felfer et al.~\cite{felfer2015voronoi} also receives a list of precipitate-forming solutes (Al, Ti and Nb). We selected the parameters on synthetic validation records. As these records specify no solute list, we selected the tessellation settings using all species except the most abundant one (Supplementary section~S4).

We retrained AtomNet with three seeds on the same training partition and used the released HiPerClust weights and the PyOD implementation of LUNAR~\cite{goodge2022lunar} with validation-selected settings (Supplementary sections~S5 and S6). We scored each comparison on identical ions.

\emph{Metrics.} We report the precision $P$, recall $R$ and $F_1=2PR/(P+R)$ of the hard assignment at the operating threshold, together with the average precision (AP) and ROC AUC of the continuous scores. Means weight specimens equally. Paired comparisons count the specimens on which a method scores higher, using exploratory two-sided exact sign tests without adjustment for multiple comparisons.

\subsection{Experimental data}
We assessed the morphology of the predicted regions and calculated the enrichment ratio $E_s=c_s(H)/c_s(\bar H)$ of each element $s$ between a predicted population $H$ and its complement. We used range files after inference to calculate these ratios and color the maps, assigning molecular ions to their first listed element. Since the model and the ranging procedure use the same spectrum, partitioning provides a consistency check, not an independent measure of accuracy.

We analyzed 24 3D reconstructions from 23 acquisitions (Supplementary section~S10): 22 datasets (21 acquisitions) were collected on a local electrode atom probe (LEAP~4000X~HR, CAMECA) in voltage- or laser-pulsing mode, including all specimens in figure~4, and two acquisitions came from the titanium atom probe of Felfer et al.~\cite{felfer2022atom}. Nimonic~90 sample~3 is an alternative reconstruction of sample~1, and Nimonic~90 sample~7 uses the range file of another acquisition. Nine of the ten Al--Mg--Si specimens (alloys 6060, 6005A and 6082, three each) come from the preaging study of Ortner et al.~\cite{ortner2024preageing}, and the Nimonic~90 and Alloy~718 specimens from a study of laser-pulsed acquisition~\cite{goebel2025thesis}. The remaining two Al datasets are Al~6060 sample~4 and nominally pure Al.

CoWAlloy5 is a polycrystalline $\gamma'$-strengthened CoNiCr-based superalloy of the CoWAlloy family, and the measured specimen is part of the study that introduced these alloys~\cite{neumeier2024advanced}. The NiAl-CrMo specimen comes from a newly developed NiAl--(Cr,Mo) alloy~\cite{titz2024design}, in which single-track electron beam remelting was used to produce a nanostructure. The tip was taken from the remelted section on top of a cast specimen, and a manuscript on this study is under review.

\subsection{Use of generative AI tools}
Generative AI tools assisted with code development, experiment planning and numerical-analysis workflows. All code, analyses and results were checked by the authors. The full statement is given in the Acknowledgments.

\section{Results and discussion}
\subsection{Precipitate segmentation of simulated specimens}
Mean phase $F_1$ fell from 0.876 in the two-phase simulations to 0.783 in the three-phase simulations (table~\ref{tab:performance}). The difference arose mainly from lower precision. In the three-phase specimens, precipitates account for only about 1\% of the ions, so even a matrix false-positive rate of 0.33\% substantially affects precision (table~\ref{tab:classical}). The $F_1$ maxima occurred at thresholds above the validation threshold of 0.569, consistent with the higher recall than precision at the operating point (Supplementary figure~S1).

Errors concentrate at precipitate--matrix interfaces and in the smallest particles (figure~\ref{fig:classical}). Two-phase samples 8 and 10 share the same undistorted parent structure. Replacing the diffuse interface with a sharp one raises $F_1$ from 0.752 to 0.883.

\begin{table}[tbp]
\caption{Reference-model performance across complete test specimens (specimen means) and boundary test crops (745\,640 supervised ions). In the two three-phase field-evaporation reconstructions, $\gamma''$ recall is 0.413 and 0.277 (Supplementary table~S3).}
\label{tab:performance}
\centering\begin{tabular}{llrrrr}\toprule
Output & Test data & $n$ & $F_1$ & AP & AUC \\ \midrule
Phase & Two-phase simulations ($\gamma/\gamma'$) & 10 & 0.876 & 0.935 & 0.989 \\
Phase & Three-phase simulations ($\gamma/\gamma'/\gamma''$) & 3 & 0.783 & 0.887 & 0.987 \\
Ordering & AtomNet test specimens & 8 & 0.750 & 0.832 & 0.941 \\
Cluster & HiPerClust test clouds & 20 & 0.962 & 0.988 & 0.989 \\
Boundary & Synthetic test crops & -- & 0.774 & 0.790 & 0.934 \\
\bottomrule\end{tabular}
\end{table}

\begin{figure}[tbp]
\centering
\includegraphics{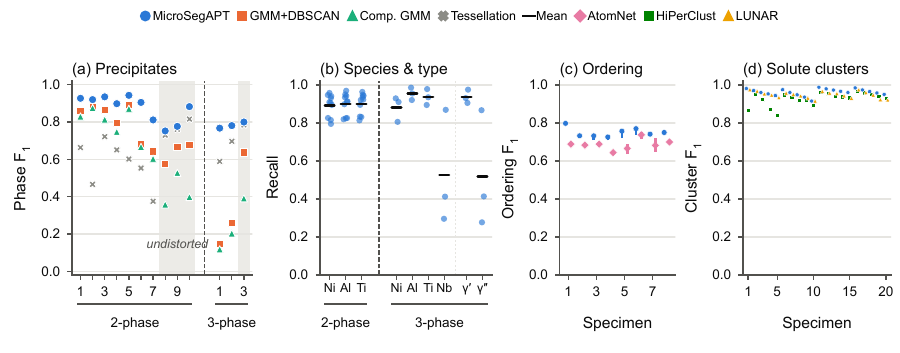}
\caption{Per-specimen benchmark results: (a) phase $F_1$ across the 13 simulations (shaded: undistorted); (b) MicroSegAPT recall by species and precipitate type; (c) ordering $F_1$ versus AtomNet (three-seed mean), and (d) cluster $F_1$ versus HiPerClust and calibrated LUNAR. In (c) and (d), blue points show the reference model. Vertical lines span the three seeds for MicroSegAPT and AtomNet.}
\label{fig:benchmark}
\end{figure}

Matrix-forming Ni is recovered almost as well as the $\gamma'$-forming solutes. In the two-phase simulations, the mean recalls are 0.892 for Ni, 0.899 for Al and 0.900 for Ti (figure~\ref{fig:benchmark}(b)). Because the reference phase head reads only the regional feature, all ions in a 0.5~nm voxel receive the same phase probability, so species recalls differ only through their spatial distribution. Ni recall remained similar when the phase head also used ion features (section~\ref{sec:ablation}).

In the three-phase simulations, the model recovered 94\% of $\gamma'$ ions but only 52\% of $\gamma''$ ions. Recovery of $\gamma''$ tracked Nb recall in every specimen (Supplementary table~S3). After simulated field evaporation, fewer than half of the $\gamma''$ ions were recovered in either reconstruction.

The boundary score in table~\ref{tab:performance} measures agreement with the prescribed interface band in synthetic crops. It gives no estimate of the physical interface width.

\subsection{Comparison with classical methods}
The reference model gave the highest $F_1$ on all thirteen simulations (table~\ref{tab:classical} and figure~\ref{fig:benchmark}(a)). Only tessellation on undistorted three-phase sample~3 exceeded the three-seed mean (Supplementary tables~S2 and S5). The reference model exceeded the strongest baseline by 0.122 for two-phase specimens (GMM + DBSCAN) and 0.093 for three-phase specimens (tessellation). The sign test against the best baseline on each specimen is exploratory ($p=2.4\times10^{-4}$), since two specimens share a parent structure.

\begin{figure}[tbp]\centering
\includegraphics{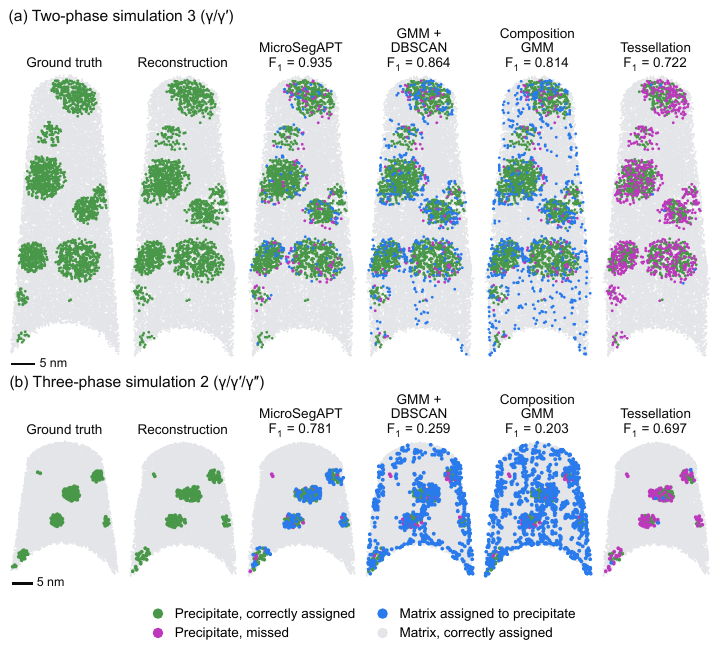}
\caption{Segmentation errors in central 10~nm slabs of (a) two-phase simulation~3 and (b) three-phase simulation~2 (shared scale per row; whole-specimen $F_1$ shown). Ground truth shows starting positions and all other panels show reconstructed positions; true-phase panels do not separate $\gamma'$ and $\gamma''$ (177 $\gamma''$ ions in (b), recall 0.277).}
\label{fig:classical}
\end{figure}

Both composition methods recover most precipitate ions. However, composition fluctuations and voxelization near interfaces and specimen surfaces also produce false positives (figure~\ref{fig:classical}). Even after DBSCAN filtering, these outnumber the true positives in the three-phase simulations (table~\ref{tab:classical}).

The tessellation search is more selective. It retains the solute-rich cores and misses about half of the precipitate ions. Its $F_1$ approaches that of the network on the four undistorted structures but falls to 0.38--0.72 after simulated field evaporation, where trajectory aberrations blur the solute density contrast. Omitting the solute list also allows matrix species depleted in the precipitates to pass the clustering test (Supplementary section~S4). Material-specific tuning may improve these results.

\begin{table}[tbp]
\caption{Mean phase segmentation metrics on the 13 simulations (matrix FPR: \% of matrix ions labeled precipitate; dash: hard-mask method without continuous score).}
\label{tab:classical}
\centering\begin{tabular}{lrrrrr}\toprule
Method & $F_1$ & AUC & Recall & Precision & Matrix FPR (\%) \\ \midrule
\multicolumn{6}{l}{\emph{Two-phase simulations} ($n=10$)} \\
MicroSegAPT & \textbf{0.876} & 0.989 & 0.894 & 0.860 & 1.17 \\
GMM + DBSCAN & 0.753 & -- & 0.924 & 0.647 & 4.84 \\
Composition GMM & 0.669 & 0.966 & 0.924 & 0.554 & 6.52 \\
Tessellation (given solutes) & 0.634 & -- & 0.490 & 0.967 & 0.08 \\
\midrule
\multicolumn{6}{l}{\emph{Three-phase simulations} ($n=3$)} \\
MicroSegAPT & \textbf{0.783} & 0.987 & 0.883 & 0.706 & 0.33 \\
GMM + DBSCAN & 0.348 & -- & 0.860 & 0.246 & 4.44 \\
Composition GMM & 0.237 & 0.948 & 0.878 & 0.143 & 6.46 \\
Tessellation (given solutes) & 0.690 & -- & 0.558 & 0.907 & 0.05 \\
\bottomrule\end{tabular}
\end{table}

\subsection{Comparison with learned methods}
\emph{Ordering.} MicroSegAPT achieved higher ordering $F_1$ than retrained AtomNet on all eight specimens ($p=7.8\times10^{-3}$, table~\ref{tab:dl} and figure~\ref{fig:benchmark}(c)). AtomNet receives true species identities, whereas our network infers them from simulated spectra. The additional synthetic and clustering data used in training also preclude attributing the difference to architecture alone (Supplementary section~S5).

\emph{Solute clusters.} On all twenty Cr-solute clouds, cluster membership $F_1$ exceeded that of both HiPerClust and LUNAR ($p=1.9\times10^{-6}$ for each comparison, figure~\ref{fig:benchmark}(d)). Selecting the LUNAR cutoff on validation data raised its $F_1$ from 0.621 to 0.948 at unchanged AP. We could not exclude overlap with the training data of the released HiPerClust weights. We also used the standard PyOD implementation of LUNAR, which differs from the APT adaptation of Stroud et al.~\cite{stroud2024testing}.

\begin{table}[tbp]\centering
\caption{Learned workflows on identical complete test specimens (means $\pm$ population SD over three seeds; MicroSegAPT also uses other training corpora).}
\label{tab:dl}
\setlength{\tabcolsep}{5pt}
\begin{tabular}{lrrr}\toprule
Method & $F_1$ & AP & AUC \\ \midrule
\multicolumn{4}{l}{\emph{Chemical ordering, eight AtomNet test specimens}} \\
MicroSegAPT, reference & 0.750 & 0.832 & 0.941 \\
MicroSegAPT, three seeds & $0.747\pm0.008$ & $0.832\pm0.002$ & $0.940\pm0.002$ \\
AtomNet, three seeds & $0.686\pm0.011$ & $0.693\pm0.011$ & $0.910\pm0.004$ \\ \midrule
\multicolumn{4}{l}{\emph{Solute clusters, twenty HiPerClust test clouds}} \\
MicroSegAPT, reference & 0.962 & 0.988 & 0.989 \\
HiPerClust, released weights & 0.927 & -- & -- \\
PyOD LUNAR, validation cutoff & 0.948 & 0.983 & 0.984 \\
PyOD LUNAR, automatic cutoff & 0.621 & 0.983 & 0.984 \\
\bottomrule\end{tabular}
\end{table}

\subsection{Semantic region labels}
Of the 847 and 177 $\gamma''$ ions in the two field-evaporation reconstructions, the phase head recovered 350 and 49. The companion (table~\ref{tab:companion}) assigned 347 and 49 of these to $\gamma''$. Precision was 0.785 and 0.395, respectively.

\begin{table}[tbp]
\caption{Reference semantic companion on the simulations (macro-$F_1$ of the category map over categories present per specimen; auxiliary membership head over all phase targets).}
\label{tab:companion}
\centering\begin{tabular}{lrrrr}\toprule
Simulation set & $n$ & Macro-$F_1$ & Membership $F_1$ & Membership AP \\ \midrule
Two-phase & 10 & 0.932 & 0.869 & 0.891 \\
Three-phase & 3 & 0.784 & 0.680 & 0.891 \\
\bottomrule\end{tabular}
\end{table}

\subsection{Application to experimental 3D reconstructions}\label{sec:experimental}
\begin{figure}[tbp]\centering
\includegraphics{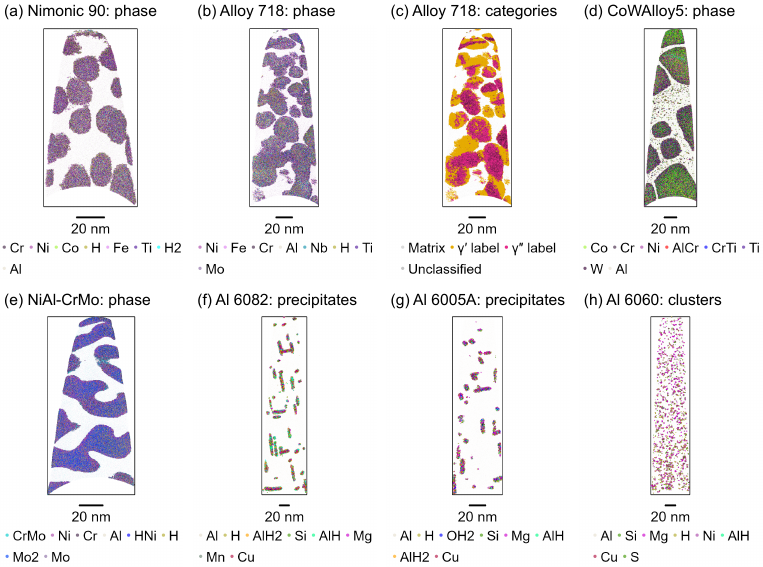}
\caption{Experimental predictions in central 10~nm slabs. Phase membership in (a) Nimonic~90 sample~5 (field factor 4.545) and (b) Alloy~718 sample~4. (c) Companion labels for (b). Unclassified ions (4.4\% of the full precipitate mask) appear in gray at 25\% opacity. Phase membership in (d) CoWAlloy5, (e) NiAl-CrMo, (f) Al~6082 sample~1 and (g) Al~6005A sample~1. (h) Solute clusters in Al~6060 sample~4. Colors denote ranged species, including molecular and overlapping peaks, except in (c).}
\label{fig:experimental}
\end{figure}

\begin{figure}[tbp]\centering
\includegraphics{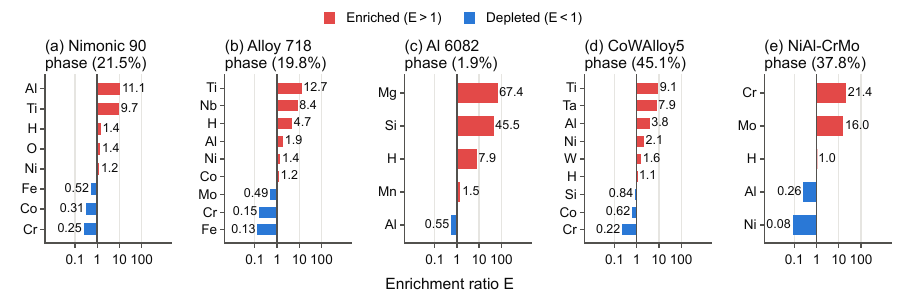}
\caption{Ranged-species enrichment ratio $E$ (species $\ge 0.1\%$ of ions) in the predicted precipitates of (a) Nimonic~90 sample~5, (b) Alloy~718 sample~4, (c) Al~6082 sample~1, (d) CoWAlloy5 and (e) NiAl-CrMo. H (including deuterium in charged Alloy~718) is shown but not interpreted. In (b), the Al bar includes unresolved $^{54}$Fe$^{2+}$ and $^{54}$Cr$^{2+}$ contributions at 27~Da (Supplementary section~S10). In (e), the 27~Da Al$^{+}$/$^{54}$Cr$^{2+}$ overlap is deconvoluted.}
\label{fig:partitioning}
\end{figure}

Figures~\ref{fig:experimental} and~\ref{fig:partitioning} show the morphology and chemical partitioning of the predicted regions in seven alloys. Table~\ref{tab:experimental} gives the corresponding ion fractions. For Nimonic~90 sample~5 (figure~\ref{fig:experimental}(a)), we increased the reconstruction radius by 10\% (field factor 4.545 instead of 5.0) and repeated inference with unchanged weights and thresholds. Both reconstructions gave a phase fraction of 21.5\%. The masks had a Dice coefficient of 0.91 on 30\,000 evenly spaced ions.

In Nimonic~90, the near-spherical precipitates are enriched about tenfold in Al and Ti, slightly enriched in Ni and depleted in Cr, Co and Fe, as expected for $\gamma'$ in a Cr- and Co-rich matrix~\cite{reed2008superalloys}.

In Alloy~718, the predicted precipitates are enriched in Ti, Nb and Al and depleted in Cr, Fe and Mo, consistent with $\gamma'$ and $\gamma''$~\cite{viskari2011alloy718}. The companion assigns 13.6\% of all ions to $\gamma'$ and 5.3\% to $\gamma''$ (figure~\ref{fig:experimental}(c), Supplementary table~S7). The $\gamma'$ population is enriched in Ti and Al and the $\gamma''$ population in Nb (Supplementary section~S10). The Al enrichment ratio for all ions in the phase mask depends strongly on the 27~Da assignment. Subtracting the estimated $^{54}$Fe$^{2+}$ and $^{54}$Cr$^{2+}$ contributions raises it from 1.87 to 6.90 (Supplementary section~S10).

In Al~6082 and Al~6005A, the phase head delineates elongated Mg- and Si-rich precipitates consistent with the needles reported by Ortner et al.~\cite{ortner2024preageing}. In Al~6060 sample~4, the cluster head identifies small aggregates enriched in the same solutes. In Al~6060 sample~2, agreement with ranging was 95.4\% overall but zero for Si (Supplementary section~S12).

In CoWAlloy5, the cuboidal precipitates are enriched in Ti, Ta, Al, Ni and W and depleted in Cr and Co. The companion assigns 36.6\% of all ions to $\gamma'$ and 7.5\% to L1$_2$. As $\gamma'$ has the L1$_2$ structure, these labels do not distinguish two physical phases.

In NiAl-CrMo, the phase head separates an interconnected Cr(Mo)-rich network from the Ni-rich phase. Correcting the 27~Da Al$^+$ peak for $^{54}$Cr$^{2+}$ changes the Al enrichment ratio only slightly (Supplementary section~S10). The reference model missed B2 ordering in NiAl~\cite{titz2024design}. The synthetic NiAl--Cr(Mo) records lacked ordering labels. Both Co-rich $\gamma/\gamma'$ and NiAl--Cr(Mo) alloys are represented in the synthetic training data.

\begin{table}[tbp]\centering
\caption{Predicted foreground percentages for the reconstructions in figure~\ref{fig:experimental} (Unranged: \% outside all ranges).}
\label{tab:experimental}
\begin{tabular}{lrrrrr}\toprule
Reconstruction & Ions (M) & Unranged & Phase & Ordering & Cluster \\ \midrule
Nimonic~90 sample~5 & 7.24 & 7.8 & 21.5 & 20.8 & 0.0 \\
Alloy~718 sample~4 & 18.26 & 1.3 & 19.8 & 19.2 & 0.0 \\
CoWAlloy5 & 27.59 & 1.0 & 45.1 & 45.5 & 0.0 \\
NiAl-CrMo alloy & 16.03 & 0.4 & 37.8 & 0.0 & 0.0 \\
Al~6082 sample~1 & 29.50 & 4.9 & 1.9 & 0.0 & 0.4 \\
Al~6005A sample~1 & 9.66 & 7.3 & 1.6 & 0.0 & 0.3 \\
Al~6060 sample~4 & 20.46 & 5.3 & 0.0 & 0.0 & 0.3 \\
\bottomrule\end{tabular}
\end{table}

In unaged Nimonic~90 sample~2, which contains no precipitates~\cite{goebel2025thesis}, the phase head marks at most 1.7\% of the ions across seeds. In the six heat-treated reconstructions the reference prediction ranges from 17.7 to 21.6\%.

We developed the pattern check (section~\ref{sec:rangefree}) on Alloy~718 samples 1--3. Correcting the assignment of the 28~Da peak from Si$^+$ to Fe$^{2+}$ reduced the variation in predicted phase fraction across seeds. Overall agreement with the range file improved, but agreement for Al fell to 47--50\% owing to overlap with $^{54}$Fe$^{2+}$ at 27~Da.

Each output head must also be interpreted within its training domain. In the six precipitate-containing Nimonic~90 reconstructions, the four Alloy~718 reconstructions and CoWAlloy5, the predicted ordering fraction equals 0.95--1.01 of the predicted phase fraction (Supplementary section~S10), although this ratio of fractions does not show that both heads mark the same ions. While the AtomNet benchmark includes ordering without chemical contrast, ordered regions in our synthetic bank also differ in composition. As a result, the experimental ordering maps may reflect $\gamma'$ chemistry rather than resolved L1$_2$ site occupancy and do not establish ordering without structural evidence such as spatial distribution maps.

Across the ten Al--Mg--Si reconstructions, we linked Mg and Si ions within 0.6~nm. We counted an aggregate for each output that marked at least half of its solute ions. Only the cluster output met this criterion for 69\% of aggregates with 10--49 solute ions, and only the phase output for 81\% of those with at least 500. At intermediate sizes, both outputs can mark the same aggregate (Supplementary figure~S4). In Al~6060 sample~4, only the cluster output met the criterion for 214 of 251 small aggregates.

\subsection{Comparison with iso-concentration surfaces}\label{sec:iso}
We also compared the predicted regions with iso-concentration surfaces~\cite{hellman2000efficacious,lorensen1987marching}. We used Al + Ti for Nimonic~90 and Al + Ti + Nb for Alloy~718, with 1~nm voxels and 1~nm Gaussian delocalization. The Otsu criterion~\cite{otsu1979threshold} sets the iso-value from the ion-weighted voxel concentrations. Other choices of solutes, delocalization and iso-value can change the mask.

On all thirteen simulations the network agreed more closely with the true labels than the iso-concentration analysis, even though the latter used true species identities. The difference was largest for the small precipitates in the three-phase simulations (table~\ref{tab:iso_sim}).

\begin{table}[tbp]
\caption{Simulation label agreement (Dice $= F_1$) of the Otsu iso-concentration reference (using true species) and the reference model.}
\label{tab:iso_sim}
\centering\begin{tabular}{lrrrr}\toprule
Simulation set & $n$ & Iso-concentration & MicroSegAPT & Model closer \\ \midrule
Two-phase & 10 & 0.826 & 0.876 & 10/10 \\
Three-phase & 3 & 0.629 & 0.783 & 3/3 \\
\bottomrule\end{tabular}
\end{table}

In the absence of independent ion labels for the experimental Ni alloys, we used Dice to quantify agreement between methods. Across all seeds, Dice ranged from 0.83 to 0.91 in the ten precipitate-containing reconstructions (table~\ref{tab:iso_real}). They represent nine acquisitions, six outside the three Alloy~718 development cases. Despite this agreement, the reference model assigned a larger fraction of ions to precipitates in all ten reconstructions (up to 1.33 times the iso-concentration fraction). This difference may reflect over-segmentation or the choice of iso-value.

\begin{table}[tbp]
\caption{Experimental Ni-alloy foreground percentages (model: reference seed) and three-seed Dice agreement (mean and range) with the iso-concentration reference. Nimonic~90 sample~5 uses the recorded field factor of 5.0. $^{\dagger}$Alternative reconstruction of sample~1; $^{\ddagger}$range file of another acquisition; $^{\S}$used to develop the pattern check.}
\label{tab:iso_real}
\centering{\small\setlength{\tabcolsep}{3.5pt}\begin{tabular}{lrrrr}\toprule
Reconstruction & Ions (M) & Iso (\%) & Model (\%) & Dice \\ \midrule
Nimonic~90 sample~1 & 9.84 & 14.7 & 17.7 & 0.87 (0.85--0.88) \\
Nimonic~90 sample~2 & 2.56 & 48.1 & 1.7 & 0.03 (0.00--0.06) \\
Nimonic~90 sample~3$^{\dagger}$ & 9.76 & 14.8 & 17.8 & 0.87 (0.85--0.88) \\
Nimonic~90 sample~4 & 3.36 & 18.3 & 19.9 & 0.87 (0.87--0.88) \\
Nimonic~90 sample~5 & 7.24 & 16.3 & 21.5 & 0.86 (0.84--0.88) \\
Nimonic~90 sample~6 & 7.17 & 19.1 & 19.6 & 0.91 (0.91--0.91) \\
Nimonic~90 sample~7$^{\ddagger}$ & 2.80 & 21.4 & 21.6 & 0.91 (0.91--0.91) \\
Alloy~718 sample~1$^{\S}$ & 10.32 & 18.3 & 21.6 & 0.88 (0.85--0.90) \\
Alloy~718 sample~2$^{\S}$ & 3.94 & 17.8 & 23.6 & 0.84 (0.83--0.85) \\
Alloy~718 sample~3$^{\S}$ & 9.99 & 14.1 & 17.6 & 0.86 (0.84--0.87) \\
Alloy~718 sample~4 & 18.26 & 16.6 & 19.8 & 0.88 (0.87--0.89) \\
\bottomrule\end{tabular}}
\end{table}

Nimonic~90 sample~2 illustrates a limitation of the Otsu criterion. This specimen contains no precipitates, its solute concentration has a single narrow population, and the Otsu iso-value then splits that population in half: the iso-concentration mask contains 48\% of the ions with a solute enrichment of only 1.5. Across seeds, the phase head marks 0.0--1.7\% (without ranging) and 0.0--0.1\% (with ranged identities) of the ions.

\subsection{Particle separation as post-processing}\label{sec:particles}
We grouped ions by density linking~\cite{ester1996density}, applying the same settings to the predicted and true precipitate masks. At an intersection over union of at least 0.5, mean particle $F_1$ across the thirteen simulations was 0.789 over three seeds (0.792 for the reference model, Supplementary section~S13). This comparison shows how ion assignments affect particle recovery. The simulations provide no independent particle annotations.

\subsection{Contribution of architectural components}\label{sec:ablation}
The voxel encoder--decoder had the largest effect on ordering. Removing it lowered ordering $F_1$ from 0.747 to 0.497, reduced cluster recovery and lowered phase $F_1$ on all thirteen simulations ($p=2.4\times10^{-4}$, table~\ref{tab:ablation} and Supplementary table~S5). Removing point attention reduced ordering performance but lowered phase $F_1$ on only nine specimens ($p=0.27$). The decrease in $\gamma''$ recall varied considerably across seeds. We assessed the boundary output separately on synthetic crops.

Adding an ion-level shortcut increased phase $F_1$ on all thirteen simulations ($p=2.4\times10^{-4}$), with the largest mean gain on the three-phase set (0.044, calculated before rounding). On separate synthetic crops, the shortcut also improved mean phase $F_1$ and reduced matrix false positives. The regional head gave higher mean precipitate recall, including for Ni away from interfaces, and higher boundary $F_1$ (Supplementary section~S8).

Removing constituent weighting increased phase $F_1$ on twelve specimens ($p=3.4\times10^{-3}$). Both variants improved mean validation scores across tasks, but only the unweighted loss improved validation phase $F_1$. The weighted regional head recovered more Ni in the two-phase specimens than either variant.

For the three superalloys in figure~\ref{fig:experimental}, the ranges across seeds overlapped with and without constituent weighting. This held for the phase fraction, Ni content of the predicted precipitates, Cr enrichment and correlation of phase probability with the local concentration of precipitate-forming solutes (Supplementary section~S8).

\begin{table}[tbp]
\caption{Architectural ablation on complete specimens (mean $\pm$ population SD over three seeds; RTX~3080, RTX~4080~SUPER, V100 or A100 GPUs). SDs below 0.0005 round to 0.000 at three decimal places. Parameters: 53.5k (32.4k without voxel encoder--decoder; 34.0k without attention).}
\label{tab:ablation}
\small\setlength{\tabcolsep}{2.4pt}
\centering\begin{tabular}{lrrrrr}\toprule
Variant & Two-phase & Three-phase & Ordering & Cluster & $\gamma''$ recall \\ \midrule
Full model & 0.873$\pm$0.003 & 0.771$\pm$0.016 & 0.747$\pm$0.008 & 0.962$\pm$0.000 & 0.513$\pm$0.026 \\
No voxel en-/decoder & 0.854$\pm$0.002 & 0.748$\pm$0.011 & 0.497$\pm$0.009 & 0.939$\pm$0.007 & 0.453$\pm$0.045 \\
No attention & 0.872$\pm$0.002 & 0.757$\pm$0.018 & 0.709$\pm$0.003 & 0.961$\pm$0.000 & 0.462$\pm$0.057 \\
Ion shortcut & 0.880$\pm$0.000 & 0.816$\pm$0.007 & 0.745$\pm$0.003 & 0.962$\pm$0.000 & 0.500$\pm$0.015 \\
No weighting & 0.876$\pm$0.000 & 0.794$\pm$0.006 & 0.747$\pm$0.005 & 0.962$\pm$0.000 & 0.526$\pm$0.012 \\
\bottomrule\end{tabular}
\end{table}

\subsection{Test-time averaging and agreement across seeds}\label{sec:consistency}
Despite random rotations during training, the predictions depend on specimen orientation and grid placement. We averaged probabilities over eight random rotations or eight combinations of half-voxel shifts (0.25~nm along each axis). Both procedures raised $F_1$ and AP at the fixed threshold on every simulation for each seed ($p=2.4\times10^{-4}$, table~\ref{tab:averaging}). The largest gain came from rotation averaging on the three-phase specimens. We use a single pass by default because either procedure requires eight network evaluations.

Variation across the shifted grids also helps identify errors. For the reference model, the standard deviation of each ion's phase probability distinguished correct from incorrect assignments with a mean AUC of 0.96, compared with 0.94 for the distance from the threshold.

\begin{table}[tbp]
\caption{Test-time averaging of the reference model on the 13 simulations (specimen means at the frozen threshold).}
\label{tab:averaging}
\centering\begin{tabular}{lrrrr}\toprule
 & \multicolumn{2}{c}{Two-phase ($n=10$)} & \multicolumn{2}{c}{Three-phase ($n=3$)} \\
Prediction & $F_1$ & AP & $F_1$ & AP \\ \midrule
Single pass & 0.876 & 0.935 & 0.783 & 0.887 \\
Eight half-voxel grid shifts & 0.888 & 0.946 & 0.824 & 0.919 \\
Eight random rotations & 0.890 & 0.948 & 0.836 & 0.929 \\
\bottomrule\end{tabular}
\end{table}

Averaging probabilities across seeds gave higher $F_1$ than averaging the individual scores on all thirteen simulations. It also outperformed the reference model on eleven specimens, although the set means changed little (0.8756 to 0.8764 for two phases and 0.7829 to 0.7811 for three).

In the seven experimental reconstructions with precipitates in table~\ref{tab:agreement}, the seeds disagreed on 1.6--4.4\% of sampled ions. The unaged control had few predicted precipitate ions and little overlap. Other outputs varied more. In NiAl-CrMo, the cluster fraction ranged from below 0.01\% to 8.34\% and the boundary fraction from 14.6\% to 58.2\% (Supplementary figure~S2).

\begin{table}[tbp]
\caption{Phase fractions (\%) for each complete reconstruction in the seed order given in Supplementary table~S4. On 30\,000 sampled ions, Unanimous and Disputed give the percentages called precipitate by all three seeds and by one or two seeds, respectively. Overlap gives the pairwise Jaccard range.}
\label{tab:agreement}
\small\setlength{\tabcolsep}{4pt}\centering\begin{tabular}{lrrrr}\toprule
Reconstruction & Phase per seed & Unanimous & Disputed & Overlap \\ \midrule
Alloy~718 sample~4 & 19.8 / 21.2 / 19.7 & 18.6 & 3.4 & 0.88--0.91 \\
Nimonic~90 sample~5 & 21.5 / 19.5 / 19.0 & 17.6 & 4.4 & 0.84--0.88 \\
CoWAlloy5 & 45.1 / 42.6 / 44.0 & 42.2 & 2.9 & 0.95--0.96 \\
NiAl-CrMo alloy & 37.8 / 38.8 / 38.8 & 37.9 & 1.6 & 0.97--0.98 \\
Alloy~718 sample~1 & 21.6 / 24.3 / 21.7 & 20.6 & 3.8 & 0.87--0.93 \\
Alloy~718 sample~2 & 23.6 / 24.4 / 23.1 & 21.8 & 4.0 & 0.88--0.90 \\
Alloy~718 sample~3 & 17.6 / 19.0 / 17.4 & 16.5 & 3.0 & 0.88--0.91 \\ \midrule
Nimonic~90 sample~2 (unaged) & 1.7 / 0.0 / 1.0 & 0.0 & 2.2 & 0.02--0.28 \\
\bottomrule\end{tabular}
\end{table}

\subsection{Effect of chemical input}\label{sec:input}
To isolate the input effect, we supplied the same ions with true identities in place of spectrum-derived features for each seed. Mean $F_1$ changed by less than 0.001 on the two-phase simulations and by $-0.012$ on the three-phase simulations, while $\gamma''$ recall rose from 0.513 to 0.546. Likewise, adding 5 or 10\% uniformly distributed background events, shifting all mass-to-charge ratios by $\pm0.02$~Da, or drawing charge states at the phase-dependent fields of the simulation input (35, 40 and 45~V\,nm$^{-1}$) changes mean phase $F_1$ by at most 0.001 for the two-phase set and 0.010 for the three-phase set.

The ranged control gave higher mean Dice agreement with iso-concentration analysis in all ten precipitate-containing reconstructions before rounding (Supplementary table~S10). This comparison also reflects training duration because the control precedes the mixed-input stage (Supplementary section~S12).

\subsection{Training reproducibility and computational cost}
Across seeds, phase $F_1$ varied more for the three-phase simulations than for the two-phase specimens. The cluster scores varied least (table~\ref{tab:ablation} and Supplementary section~S8).

Computing the four binary outputs took a median of 10.9~s per simulated specimen on an NVIDIA RTX~3080. Inference on the reconstructions in figure~\ref{fig:experimental} took longer, largely because neighboring tiles share context ions (Supplementary section~S9). The third training stage took about 8~h on an RTX~4080~SUPER or RTX~3080 with a peak allocation of 3.0~GB. These timings describe individual runs.

\subsection{Scope and outlook}
We inspected the experimental reconstructions during development. We evaluated all six configurations (the full model, four ablations and the stored-spectra control) with three seeds on the same thirteen simulations.

The phase benchmark covers only Ni-based alloys. Assigning one evaporation field per phase omits preferential retention and trajectory differences due to species-specific fields within a phase. The simulated spectra also assume known species and prescribed peak shapes.

Peak identification requires a well-calibrated spectrum. Broad or shifted peaks and molecular ions absent from the isotope table complicate assignment. Even in the simulations, fewer than half of the Nb ions were identified correctly. Spatial resolution is also limited because the phase probability is constant within each 0.5~nm voxel.

Suppressing high-attention connections changed phase probabilities more than suppressing random connections, but about as much as suppressing connections matched by species and distance (Supplementary section~S11). Although density linking recovers most simulated particles (section~\ref{sec:particles}), accurate particle counts and separation of touching precipitates will require a benchmark with independent particle annotations that scores ion ownership, fragmentation and count errors.

\section{Conclusions}
MicroSegAPT delineates precipitate regions from ion positions and a calibrated mass spectrum. In two-phase simulations, it recovered matrix-forming Ni nearly as well as Al and Ti. The reference model outperformed the three classical methods and iso-concentration analysis on all thirteen simulations. Recovery was lower for the sparsely sampled Nb-rich $\gamma''$ precipitates after simulated field evaporation. On separate benchmarks the network also outperformed the tested methods for ordering and clustering.

In experimental alloys, the predicted regions showed the expected solute partitioning. The network consistently assigned more ions to precipitates than iso-concentration analysis did in the ten precipitate-containing Ni-alloy reconstructions. Ion-aligned annotations with documented uncertainties would allow a direct comparison of interface positions.

\ack{During manuscript preparation and the associated research workflow, the authors used ChatGPT (GPT-6, accessed through Codex) and Claude (Claude Opus 5.5 and Claude Fable 5.2, Anthropic, accessed through Claude Code) to assist with drafting and revising text, literature discovery, experiment planning, code development, and numerical-analysis workflows. All outputs were critically reviewed and edited, and all scientific claims and references were verified by the authors, who take full responsibility for the manuscript.}

\smallskip\noindent The authors declare no competing interests.
\roles{M.M.: conceptualization, methodology, software, validation, formal analysis, investigation, experimental work, data curation, visualization, project administration, resources, and writing--original draft and review/editing. B.O., E.G., J.V. and P.O.: sample preparation and APT data collection. P.F.: writing--review and editing, supervision and funding acquisition.}

\data{The training and inference code and trained weights are publicly available in the MicroSegAPT repository (\url{https://github.com/mehrpad/MicroSegAPT}, commit \texttt{2f359bb}). The training bank for the binary model is archived at \url{https://doi.org/10.5281/zenodo.25526758}. The experimental reconstructions and field-evaporation simulation data are available from the corresponding author upon reasonable request.}

\suppdata{The Supplementary Information provides details on the model, training procedures, datasets, and additional analyses. The model code and trained model weights are described in the Data availability statement.}
\medskip
\begingroup\footnotesize\setlength{\bibsep}{1.5pt plus 0.2pt minus 0.2pt}

\endgroup
\clearpage
\setcounter{section}{0}
\setcounter{figure}{0}
\setcounter{table}{0}
\setcounter{equation}{0}
\renewcommand{\thesection}{S\arabic{section}}
\renewcommand{\thetable}{S\arabic{table}}
\renewcommand{\thefigure}{S\arabic{figure}}
\renewcommand{\theequation}{S\arabic{equation}}
\renewcommand{\theHsection}{supp.\arabic{section}}
\renewcommand{\theHtable}{supp.\arabic{table}}
\renewcommand{\theHfigure}{supp.\arabic{figure}}
\renewcommand{\theHequation}{supp.\arabic{equation}}
\fancyhead[L]{\small\sffamily MicroSegAPT\quad Supplementary Information}
\thispagestyle{plain}
\pdfbookmark[0]{Supplementary Information}{suppinfo}
{\noindent\color{ink}\sffamily\bfseries Supplementary Information\par}
\vspace{3mm}
{\noindent\raggedright\sffamily\bfseries\fontsize{16}{20}\selectfont\paperTitle\par}
\vspace{3mm}
{\noindent\raggedright Mehrpad Monajem, Benedict Ott, Erik G\"obel, Jan Vollh\"uter, Patrick Ortner and Peter Felfer\par}
\medskip
\noindent Sections~S1--S3 specify the model, training procedure and datasets. Sections~S4--S9 report the baselines, per-specimen results, reproducibility, ablation and computational cost, and sections~S10--S13 cover the experimental data, attention interventions, peak identification and the iso-concentration reference with particle separation. Throughout, figures and tables from the main text are referred to as main figures and main tables.

\section{Model inputs and architecture}\label{sec:model}
Each ion has twelve input features computed from the specimen's mass spectrum (main text). Features 1--10 are the standardized elemental attributes, averaged over the two elements that explain the ion's mass peak using their local probabilities and multiplied by the explained fraction of that peak. Feature 11 is this explained fraction, and feature 12 is $\log(1+\max(m_i,0))/6$, where $m_i$ is the mass-to-charge ratio. Reconstructed coordinates define the spatial neighborhoods; labels, particle IDs, element lists and material names are never used as inputs.

Peak identification uses the same constants for every specimen. The mass-to-charge histogram (0.01~Da bins up to 220~Da) is smoothed with a Gaussian of two bins. A peak is accepted solely from its smoothed height (at least 1.5 counts) and prominence (at least one count and 30\% of its height), without reference to any element. Each peak $p$ receives a region bounded by neighboring minima, with position $m_p$ and area $A_p$ equal to the fraction of all detected events in that region.

A candidate $c=(e,q)$ is an element $e$ in charge state $q\in\{1,2,3\}$ with isotope positions $M_{ek}/q$ and natural abundances $a_{ck}$, covering all tabulated elements. Isotope $k$ of candidate $c$ matches peak $p$ with weight $K_{ckp}$, which equals one within tolerance $\tau=0.05+0.003\,m$~Da of the expected position, decreases beyond it as a Gaussian of width $0.3\,\tau$, and is zero beyond $1.75\,\tau$. The candidate footprint on the spectrum is $w_{cp}=\sum_k a_{ck}K_{ckp}$.

The spectrum is explained globally by matching pursuit. Let $R_p$ be the unexplained remainder, initially $R_p=A_p$. For each candidate, the observed isotope abundances in the remainder are $o_{ck}=\sum_p K_{ckp}R_p$, compared with natural abundances via the cosine similarity
\begin{equation}
\cos_c=\frac{\mathbf{o}_c\cdot\mathbf{a}_c}{\lVert\mathbf{o}_c\rVert\,\lVert\mathbf{a}_c\rVert}.
\label{eq:si_cosine}
\end{equation}
The candidate amplitude supported by the remainder is
\begin{equation}
\alpha_c=\min\!\left(\frac{\mathbf{o}_c\cdot\mathbf{a}_c}{\mathbf{a}_c\cdot\mathbf{a}_c},\;1.15\min_{k\in\mathcal{M}_c}\frac{o_{ck}}{a_{ck}}\right),
\label{eq:si_amount}
\end{equation}
where $\mathcal{M}_c$ holds the major isotopes with at least 10\% of the largest abundance. The first term is the least-squares amplitude, and the second prevents a candidate from claiming more than its weakest major isotope supports (with the factor 1.15 tolerating a 15\% deficit). Candidates are ranked by
\begin{equation}
s_c=\cos_c^{4}\;\alpha_c\sum_p w_{cp}\;b_c ,
\label{eq:si_score}
\end{equation}
set to zero when $\mathbf{o}_c\cdot\mathbf{a}_c\le0$. The fourth power prioritizes isotope-ratio agreement over raw peak area. The tie-breaking factor $b_c$ lowers the score by up to 10\% with the abundance-weighted distance between expected and observed peak positions, and by 0.5\% if no other charge state of the element was found in a first pass, using no list of expected elements. At each step, the highest-scoring candidate is accepted and $\alpha_c w_{cp}$ is subtracted from $R_p$ (clamping negative values to zero), stopping when no candidate scores positively, when the best candidate explains less than $2\times10^{-5}$ of events, or after 80 steps.

Because the pursuit evaluates candidates only against the non-negative remainder, a candidate whose minor isotopes overlap already explained peaks is not penalized there and can displace the correct species on a strong peak. To guard against this, the pattern check tests each accepted candidate holding at least 2\% of events against every rival matching at least 10\% of the candidate's footprint on its strongest peak, provided the rival's element was accepted in another charge state and its lines lie no more than $0.25\,\tau$ farther from that peak than the candidate's. All accepted candidate amplitudes are fitted jointly to $A_p$ by non-negative least squares minimizing $\sum_p(A_p-\hat A_p)^2/(A_p+10^{-3})$, once with the candidate and once with the rival in its place. If the rival reduces the weighted error by more than 0.01 times the candidate's event fraction, the candidate is excluded and the pursuit is repeated without it (at most three times). For each peak, the final fit gives the explained fraction $f_p=\min\!\big(\sum_c \alpha_c w_{cp}/A_p,\,1\big)$ and the two leading candidates.

A peak is treated as shared when its second candidate accounts for at least 2\% of its explained events. Because phase compositions vary spatially, shared peaks are unmixed locally across adaptive voxels arranged so that each 27-voxel block $v$ contains about 300 ions. In block $v$, peak counts $h_{vp}$ are modeled as Poisson variables with mean $\lambda_{vp}=\sum_c \alpha_{vc}w_{cp}+n_vB_p$, where $n_v$ is the ion count in the block and $B_p$ is the fixed unexplained part of peak $p$. Starting from the global amplitudes, $\alpha_{vc}$ is refined over 40 expectation--maximization updates, and each ion in a shared peak receives the local probability $\pi_{vp}$ of the first candidate (stored in 32 levels; at least 0.98 for unshared peaks). Events whose peak has $f_p<0.5$ are removed as background before inference and inherit the prediction of the nearest retained ion.

The binary model (main figure~1) has width 32 and two four-head attention blocks operating on patches of at most 64 ions within 2~nm windows (alternating 0 and 1~nm offsets). In parallel, a regional path operates over occupied 0.5, 1 and 2~nm cells with six-connected stencils and skip connections. The phase head reads 32 regional channels, whereas the other heads read 64 fused channels. The 53\,452 parameters include the auxiliary eight-channel cluster embedding. Complete simulations, benchmark point clouds and experimental reconstructions are processed in one or more tiles with a 24~nm core, a 16~nm halo and at most three million context ions. Outputs are returned in the original ion order.

The semantic companion combines the frozen 64-channel features with the 12 input features and their means over $3\times3\times3$ blocks of 0.7 and 1.4~nm voxels around each ion, minus the mean of the context, in three graph blocks of width 64 (up to sixteen neighbors within 2~nm). The composition cluster category applies only within the phase mask and is distinct from the binary solute-cluster label.

\section{Training objective, model selection and operating thresholds}\label{sec:objective}
For head $h$, let $V_h$ be the valid supervised ions within the crop core, $y_i\in\{0,1\}$ the target, $z_i$ the logit and $p_i=\sigma(z_i)$. The positive weight is
\begin{equation}
a_h=\operatorname{clip}\!\left(\frac{|V_h|-\sum_{i\in V_h}y_i}{\max(\sum_{i\in V_h}y_i,1)},1,8\right),
\end{equation}
and the head loss is
\begin{align}
\mathcal{L}_h={}&\frac{1}{|V_h|}\sum_{i\in V_h}w_i\left[-a_hy_i\log p_i-(1-y_i)\log(1-p_i)\right]\\
&+0.25\,\mathbf{1}_{\{\sum_{i\in V_h}y_i>0\}}\left[1-\frac{2\sum_{i\in V_h}p_i y_i+1}{\sum_{i\in V_h}p_i+\sum_{i\in V_h}y_i+1}\right].
\end{align}
For ordering, cluster and boundary targets, $w_i=1$; for the phase target, we divide the number of supervised ions by the product of the number of elements present and the count of the corresponding element, cap the weight at 10 and normalize to unit mean. Heads without valid targets are skipped. The total objective sums the phase, ordering and cluster losses together with $0.25\mathcal{L}_{\mathrm{boundary}}$ and two regularizers weighted at 0.05: a phase-consistency term on valid same-label neighbor edges, and a cluster-affinity term on normalized eight-dimensional embeddings (with logits equal to four times their dot product and positive edges sharing a nonzero cluster identity).

MicroSegAPT is trained in three stages using AdamW (weight decay $10^{-4}$), cosine learning-rate schedules, 160 updates per epoch and at most 16\,384 context ions per crop. The first stage runs for 40 epochs from random weights (learning rate $3\times10^{-4}$), and the second runs for 40 epochs with a cluster-containing record drawn every fourth update ($10^{-4}$); both use supplied species identities. The third stage continues for 640 epochs ($10^{-4}$, with cluster replay) under mixed input: each training crop receives supplied identities with probability 0.5 and spectrum-derived features otherwise, whereas validation always uses spectrum-derived features.

In the mixed-input stage, checkpoints are chosen by the validation selection score, defined as the harmonic mean of AP and $F_1$ across five validation domains (synthetic phase, ordering and cluster targets, AtomNet and HiPerClust), each pooled over supervised ions in fixed validation crops. Ions with missing labels are masked, undefined values are omitted, and the earliest epoch wins a tie. At each evaluation, every head's threshold maximizes $F_1$ pooled over all its validation ions. For seeds 17, 42 and 73, the selected third-stage epochs are 610, 628 and 557, achieving validation scores of 0.85515, 0.84956 and 0.85508. The second-stage checkpoints (epochs 23, 28 and 26) serve as ranged-input controls. Each backbone's semantic companion is trained for 24 epochs of 200 updates (AdamW, learning rate $3\times10^{-4}$ with cosine decay to $10^{-5}$) on the frozen backbone to minimize $0.25L_{\rm membership}+L_{\rm subtype}+0.5L_{\rm transition}$. Membership and transitions between neighboring region labels use balanced binary cross-entropy. Subtype uses class-weighted cross-entropy on named foreground ions. We sampled a category (including records without a named category), a family, a record and a tile in turn, uniformly at each step. We selected the companion checkpoint by pooled validation macro-$F_1$ before the neighbor check.

The frozen operating thresholds of the reference model are 0.569283 (phase), 0.691735 (ordering), 0.576591 (clustering) and 0.655655 (boundaries). They were selected on validation data and are never adjusted per material or specimen.

\section{Datasets, splits and evaluation supports}\label{sec:data}
Table~\ref{tab:datasets} separates training records from the complete-specimen evaluation. Record counts are not independent materials. The raw bank contains 984 training, 324 validation and 270 test synthetic records in the 41 families of the main text, 28/4/8 AtomNet ordering records (split in manifest order) and 40/20/20 HiPerClust records (every fourth is test and the preceding one validation). For validation and test, the fixed crop protocol keeps the first two manifest records per synthetic family and all benchmark records, whereas the companion uses 1\,158 separately annotated synthetic records from 33 families. The HiPerClust records are Cr-solute point clouds whose positive membership is a nonzero supplied cluster identity. These clouds have no phase or ordering labels. Of the two Al--Mg--Si families, one contains Mg--Si co-clusters alone and the other also contains $\beta''$ needles of overlapping apparent sizes. Only solute ions are positive cluster targets. Cluster membership is masked below five observed solute members. All ions of a needle are phase positives and cluster negatives. Here $\beta''$ denotes Mg--Si needles. The companion's $\beta$ label refers to the Ti--Al--V system. Co-clusters have no phase boundary.

\begin{table}[tbp]
\caption{Dataset supports of the binary model, the semantic companion and the evaluations.}
\label{tab:datasets}
\centering\begin{tabular}{lrrrl}\toprule
Component & Train & Validation & Test & Unit \\ \midrule
Binary crop protocol & 1\,052 & 106 & 110 & selected raw sources \\
Semantic companion & 684 & 264 & 210 & registered specimens \\
Simulated phase test & 0 & 0 & 13 & complete simulations \\
AtomNet ordering test & 0 & 0 & 8 & complete test specimens \\
HiPerClust cluster test & 0 & 0 & 20 & complete test specimens \\
\bottomrule\end{tabular}
\end{table}

The synthetic records pair clean and degraded views of the same structures, and no source or geometry group crosses the splits. The boundary target is the band $|d|\leq0.4$~nm of the stored distance field, a generator annotation rather than a calibrated interface width. Because no training, benchmark or simulation record carries a measured mass spectrum, every ion's mass-to-charge value is synthesized from its true species at instrument resolution (natural isotope abundances, charge states at 35~V\,nm$^{-1}$, peaks 0.03~Da wide and 10\% thermal tails) rather than taken from the broad stored values of the degraded views (section~\ref{sec:identification}).

The simulated test set comprises ten Nimonic~90-inspired two-phase specimens ($\gamma'$ in $\gamma$) and three Alloy~718-inspired three-phase specimens ($\gamma'$ and $\gamma''$ in $\gamma$) from TAPSim~\cite{oberdorfer2013full}. Two-phase samples 1--7 and three-phase samples 1--2 are 3D reconstructions of simulated field evaporation. By contrast, two-phase samples 8--10 and three-phase sample~3 are undistorted input structures (sample~8: single crystal with a diffuse $\gamma/\gamma'$ interface; sample~9: polycrystal with diffuse interfaces; sample~10 and three-phase sample~3: single crystals with sharp interfaces). The benchmark test sets contain eight ordering and twenty clustering specimens~\cite{yu2024atomnet,tang2026hiperclust}, and every model is evaluated on every specimen.

\section{Classical baselines}\label{sec:classical}
Composition GMM evaluates voxel sizes of 0.5, 1 and 2~nm, two or three diagonal-covariance components and posterior thresholds of 0.2, 0.5 and 0.8 (three initializations, seed 42). Spatial DBSCAN filters foreground voxels with a radius of 1.8 voxel spacings and minimum populations of three or eight voxels.

The tessellation search follows Felfer et al.~\cite{felfer2015voronoi}. Each precipitate-forming solute named by the user (Al, Ti and Nb for all thirteen simulations) is tessellated separately, and each ion receives one quarter of the volume of its incident tetrahedra. The volume threshold is placed where the measured cumulative distribution exceeds that of randomly drawn positions most, and a species counts as clustered only if this excess reaches a minimum cumulative difference (0.02, 0.05, 0.10 or 0.20). Ions below the threshold that share a Delaunay edge form clusters, which must contain at least 10 or 30 ions or exceed the largest cluster of the randomized data. Every ion inside a tetrahedron whose four vertices belong to one cluster is then assigned to the precipitate.

All settings were selected by mean phase $F_1$ on 66 synthetic validation records and frozen before scoring the simulations. The baseline protocol used complete records with valid phase labels from a separate manifest. The multitask crop protocol selected two records per family (82 in total). The lists share 62 identifiers. Because these records declare no precipitate formers, we selected the tessellation settings (significance 0.02, randomized size limit) using a variant that analyzes every species except the most abundant one; on the simulations, that variant reaches a mean $F_1$ of only 0.327 and 0.358. Both GMM pipelines used 1~nm voxels, three components and a posterior cutoff of 0.2. DBSCAN required eight voxels.

\begin{figure}[tbp]\centering
\includegraphics{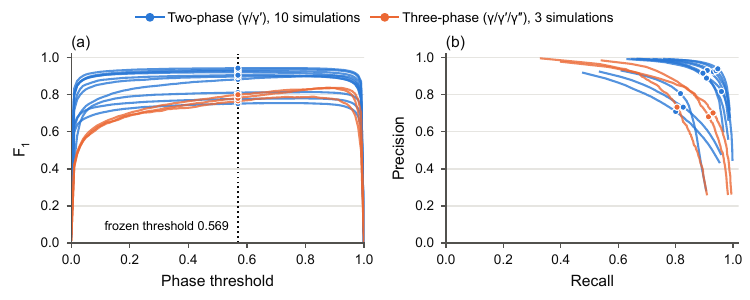}
\caption{Reference-model phase threshold sweeps on the 13 simulations: (a) $F_1$ versus threshold (dotted: frozen threshold) and (b) precision versus recall (dots: operating points).}
\label{fig:threshold}
\end{figure}

Table~\ref{tab:classical_all} lists the per-specimen results. In the threshold sweep (figure~\ref{fig:threshold}), the largest gain in $F_1$ over the frozen operating point was 0.021 for the two-phase simulations (mean 0.003). For three-phase samples 1--3 the maxima occurred at 0.82, 0.88 and 0.89, with gains of 0.022, 0.057 and 0.036, respectively. The sweeps use the test labels for illustration only and select nothing. We did not optimize the classical baselines on individual simulations. All comparisons use the validation settings.

\begin{table}[tbp]\centering
\caption{Per-specimen phase $F_1$ at validation-selected settings (tessellation given Al, Ti and Nb; two-phase samples 8--10 and three-phase sample~3 are undistorted).}
\label{tab:classical_all}
\begin{tabular}{lrrrr}\toprule
Simulation & MicroSegAPT & GMM & GMM + DBSCAN & Tessellation \\ \midrule
Two-phase sample 1 & 0.928 & 0.830 & 0.858 & 0.663 \\
Two-phase sample 2 & 0.921 & 0.876 & 0.881 & 0.466 \\
Two-phase sample 3 & 0.935 & 0.814 & 0.864 & 0.722 \\
Two-phase sample 4 & 0.899 & 0.748 & 0.795 & 0.651 \\
Two-phase sample 5 & 0.944 & 0.872 & 0.892 & 0.602 \\
Two-phase sample 6 & 0.906 & 0.667 & 0.681 & 0.553 \\
Two-phase sample 7 & 0.812 & 0.604 & 0.642 & 0.375 \\
Two-phase sample 8 & 0.752 & 0.358 & 0.576 & 0.730 \\
Two-phase sample 9 & 0.777 & 0.528 & 0.666 & 0.761 \\
Two-phase sample 10 & 0.883 & 0.398 & 0.676 & 0.816 \\ \midrule
Three-phase sample 1 & 0.767 & 0.118 & 0.148 & 0.589 \\
Three-phase sample 2 & 0.781 & 0.203 & 0.259 & 0.697 \\
Three-phase sample 3 & 0.800 & 0.391 & 0.638 & 0.785 \\
\bottomrule\end{tabular}
\end{table}

\section{Ordering comparison with AtomNet}\label{sec:atomnet}
AtomNet uses the released PointNet architecture~\cite{yu2024atomnet,qi2017pointnet} with 32-neighbor inputs and its second self-training stage. An adapter restores the released chemistry encoding and expresses coordinates in units of 0.3587~nm. The two stages train for 20 and 10 epochs (batch size 256, Adam, learning rate $10^{-3}$, checkpoint of minimum validation loss), and the threshold maximizes pooled $F_1$ on the four validation specimens (seeds 17, 42 and 73; RTX~3080 graphics processing units (GPUs), TensorFlow~2.15.1). While AtomNet receives true species and trains only on the 28 ordering specimens, MicroSegAPT reads a spectrum synthesized from those species (section~\ref{sec:data}) and also trains on synthetic and clustering data. This therefore represents a common-test comparison rather than an equal-data architecture comparison. The reference model scores higher than seed-averaged AtomNet on all eight specimens (main figure~2(c); $p=7.8\times10^{-3}$), while seeds 42 and 73 score higher on eight and seven, respectively. The AtomNet seeds reach ordering $F_1$ scores of 0.671, 0.688 and 0.698.

\section{Solute-cluster comparison}\label{sec:cluster}
All methods use the twenty complete Cr-solute test clouds, with settings selected on twenty separate validation clouds. HiPerClust uses the released ResNet-50 and ConvNeXt-Tiny weights~\cite{tang2026hiperclust}: each 20~nm cube is represented by three orthogonal $100\times100$ projections, the rounded mean predicted count initializes $k$-means, and HDBSCAN filters the result. Validation selected ResNet-50, a radius of 3~nm (1, 2 or 3~nm) and a persistence cutoff of 0.10 (0, 0.06 or 0.10). Cubes with at most 300 ions are predicted negative. Overlap with the training data of the released weights is unknown.

LUNAR uses PyOD~2.0.5 WEIGHT scoring with ten neighbors and fifty epochs~\cite{goodge2022lunar}, fitted without labels on a one-third subsample of at most 50\,000 ions (three seeds, scores averaged). In addition to automatic KARCH thresholding, a global cutoff of $-0.01946$ is selected from 1\,001 validation-score quantiles. This is not the deeper atom probe tomography (APT)-specific network of Stroud et al.~\cite{stroud2024testing}, whose implementation was unavailable. MicroSegAPT scores higher on all 20 specimens against both HiPerClust and the calibrated LUNAR ($p=1.9\times10^{-6}$; main figure~2(d)).

\section{Constituent and precipitate-type recovery}\label{sec:species}
Table~\ref{tab:species} breaks down precipitate recall by element and phase type for the reference model. In the three-phase simulations, mean Nb recall is 0.525 (44--1\,355 Nb precipitate ions per specimen) and stays within 0.018 of $\gamma''$ recall in every specimen, consistent with the Nb deficit arising mainly from missed $\gamma''$. Species labels serve only for this bookkeeping. Because the phase head reads only the regional feature, every ion in a 0.5~nm voxel receives the same phase probability, so species recalls differ only through the spatial distribution of the species. The ablation in section~\ref{sec:scratch} tests constituent weighting directly.

\begin{table}[tbp]\centering
\caption{Recall of precipitate ions by species and precipitate type at the frozen threshold (reference model).}
\label{tab:species}
\begin{tabular}{lrrrrrr}\toprule
Simulation & Ni & Al & Ti & Nb & $\gamma'$ & $\gamma''$ \\ \midrule
Two-phase sample 1 & 0.931 & 0.934 & 0.936 & -- & -- & -- \\
Two-phase sample 2 & 0.909 & 0.914 & 0.921 & -- & -- & -- \\
Two-phase sample 3 & 0.941 & 0.942 & 0.943 & -- & -- & -- \\
Two-phase sample 4 & 0.906 & 0.911 & 0.922 & -- & -- & -- \\
Two-phase sample 5 & 0.947 & 0.950 & 0.948 & -- & -- & -- \\
Two-phase sample 6 & 0.895 & 0.898 & 0.895 & -- & -- & -- \\
Two-phase sample 7 & 0.815 & 0.824 & 0.831 & -- & -- & -- \\
Two-phase sample 8 & 0.795 & 0.819 & 0.813 & -- & -- & -- \\
Two-phase sample 9 & 0.826 & 0.826 & 0.833 & -- & -- & -- \\
Two-phase sample 10 & 0.957 & 0.969 & 0.963 & -- & -- & -- \\ \midrule
Three-phase sample 1 & 0.805 & 0.920 & 0.894 & 0.412 & 0.905 & 0.413 \\
Three-phase sample 2 & 0.910 & 0.955 & 0.935 & 0.295 & 0.931 & 0.277 \\
Three-phase sample 3 & 0.929 & 0.985 & 0.978 & 0.869 & 0.975 & 0.867 \\
\bottomrule\end{tabular}
\end{table}

\section{Training reproducibility and ablation}\label{sec:scratch}
In the order shown in table~\ref{tab:seeds}, the first run used an NVIDIA RTX~4080~SUPER and the other two used RTX~3080 GPUs. The third stage took 8.2--8.4~h with a peak GPU memory of 2.9--3.0~GB. Each frozen backbone received its own semantic companion.

Table~\ref{tab:seeds} compares the three seeds (population standard deviation of the phase $F_1$: 0.0029 and 0.0162; ordering AP and AUC: $0.832\pm0.002$ and $0.940\pm0.002$).

We chose the probability and neighbor thresholds that maximized mean foreground macro-$F_1$ across seeds on 264 validation records. Within each seed, we pooled ions and required at least 95\% retention of all provisional labels and of correct labels in each category.

For evaluation, we averaged category $F_1$ over the classes present in each specimen, including the matrix. Unclassified ions counted as misses for their true class. Before filtering, mean macro-$F_1$ was 0.9309 and 0.7606 on the two- and three-phase simulations, respectively. Of the labels withheld across seeds, 88.4\% and 97.9\% were incorrect, including assignments to matrix ions. On the 210 synthetic test records, the mean changed little (0.8258 to 0.8255). Table~\ref{tab:category_test} gives the scores by category.

\begin{table}[tbp]
\caption{$F_1$ of MicroSegAPT across three seeds on complete test specimens.}
\label{tab:seeds}
\centering\begin{tabular}{lrrrr}\toprule
Evaluation & Seed 17 & Seed 42 & Seed 73 & Mean \\ \midrule
Two-phase simulations & 0.8756 & 0.8690 & 0.8748 & 0.8731 \\
Three-phase simulations & 0.7829 & 0.7484 & 0.7826 & 0.7713 \\
AtomNet ordering & 0.7505 & 0.7549 & 0.7363 & 0.7473 \\
HiPerClust cluster membership & 0.9618 & 0.9620 & 0.9616 & 0.9618 \\ \midrule
Two-phase categories & 0.9323 & 0.9289 & 0.9319 & 0.9310 \\
Three-phase categories & 0.7839 & 0.7355 & 0.7770 & 0.7655 \\
\bottomrule\end{tabular}
\end{table}

\subsection*{Architectural ablation}
We used validation to select checkpoints and thresholds separately for each architecture. The ablations test individual design choices with the same seeds and training bank. Removing the voxel encoder--decoder passes the 0.5~nm cell features directly to the heads without the three-level stencil encoder and its decoder. Removing point attention drops both attention blocks while leaving the regional path unchanged. Adding an ion shortcut lets the phase head read concatenated ion and regional features, and removing constituent weighting retains class and phase-type balancing in the phase loss.

We used each run's validation thresholds on all thirteen simulations, eight ordering specimens and twenty cluster specimens (RTX~3080, RTX~4080~SUPER, V100 or A100 GPUs; table~\ref{tab:ablation_specimens}). Validation rows give three-seed means across tasks (section~S2) and for phase $F_1$ on synthetic crops. In the same seed order, the shortcut scored 0.8540, 0.8470 and 0.8626 and the unweighted loss 0.8530, 0.8541 and 0.8598.

We tested the effect of constituent weighting on three experimental superalloys using the validation threshold of each run (RTX~3080, V100 or A100). Range files were used only for scoring. We correlated the phase probability with the local fraction of Al, Ti, Nb and Ta in 4~nm voxels containing at least 200 ranged ions. The phase fractions follow the order in table~\ref{tab:seeds}.

\begin{center}\small
\begin{tabular}{lrr}\toprule
Reconstruction & Weighted (\%) & Unweighted (\%) \\ \midrule
Nimonic~90 sample~5 & 21.5 / 19.5 / 19.0 & 24.1 / 17.2 / 18.2 \\
Alloy~718 sample~4 & 19.8 / 21.2 / 19.7 & 21.2 / 19.6 / 19.3 \\
CoWAlloy5 & 45.1 / 42.6 / 44.0 & 45.2 / 44.7 / 44.1 \\ \bottomrule
\end{tabular}
\end{center}

\begin{table}[tbp]\centering
\caption{Per-specimen phase $F_1$ of ablation variants (three-seed means), plus benchmark $F_1$, precipitate-type recall and matrix false-positive rate (FPR).}
\label{tab:ablation_specimens}
{\small\renewcommand{\arraystretch}{0.94}\setlength{\tabcolsep}{4pt}\begin{tabular}{lrrrrr}\toprule
Specimen & Full & No voxel & No attention & Shortcut & No weighting \\ \midrule
Validation score & 0.8533 & 0.7177 & 0.8278 & 0.8545 & 0.8557 \\
Validation phase $F_1$ & 0.7639 & 0.7140 & 0.7416 & 0.7605 & 0.7656 \\ \midrule
Two-phase sample 1 & 0.925 & 0.904 & 0.923 & 0.930 & 0.927 \\
Two-phase sample 2 & 0.920 & 0.907 & 0.919 & 0.923 & 0.920 \\
Two-phase sample 3 & 0.933 & 0.915 & 0.931 & 0.938 & 0.936 \\
Two-phase sample 4 & 0.895 & 0.874 & 0.892 & 0.904 & 0.900 \\
Two-phase sample 5 & 0.943 & 0.929 & 0.941 & 0.945 & 0.943 \\
Two-phase sample 6 & 0.903 & 0.883 & 0.901 & 0.907 & 0.904 \\
Two-phase sample 7 & 0.806 & 0.800 & 0.806 & 0.813 & 0.811 \\
Two-phase sample 8 & 0.750 & 0.724 & 0.750 & 0.762 & 0.751 \\
Two-phase sample 9 & 0.776 & 0.750 & 0.773 & 0.785 & 0.778 \\
Two-phase sample 10 & 0.881 & 0.853 & 0.883 & 0.892 & 0.891 \\
Three-phase sample 1 & 0.761 & 0.716 & 0.735 & 0.795 & 0.770 \\
Three-phase sample 2 & 0.778 & 0.771 & 0.749 & 0.825 & 0.805 \\
Three-phase sample 3 & 0.775 & 0.757 & 0.788 & 0.827 & 0.808 \\ \midrule
Ordering (8) & 0.747 & 0.497 & 0.709 & 0.745 & 0.747 \\
Cluster (20) & 0.962 & 0.939 & 0.961 & 0.962 & 0.962 \\
$\gamma'$ recall & 0.938 & 0.812 & 0.949 & 0.930 & 0.918 \\
$\gamma''$ recall & 0.513 & 0.453 & 0.462 & 0.500 & 0.526 \\
Matrix FPR (\%) & 1.03 & 1.10 & 1.04 & 0.87 & 0.83 \\
\bottomrule\end{tabular}}
\end{table}

\noindent\begin{minipage}{\linewidth}
\emph{Confirmation on synthetic crops.} We generated two disjoint sets of 624 records each (including paired views and controls) with fresh seeds for the same 41 families. Within each set we pooled supervised ions from identical crops at fixed validation thresholds. Ni recall excludes the interface band. The first set compares three-seed means. The shortcut improved phase $F_1$ for every seed, but cluster $F_1$ fell in the first run. The second set compares single runs (seeds in parentheses), so weighting and seed effects cannot be separated.
\begin{center}\small
\setlength{\tabcolsep}{3.5pt}
\begin{tabular}{lrrrrrrr}\toprule
& \multicolumn{4}{c}{Phase segmentation} & \multicolumn{3}{c}{$F_1$} \\
\cmidrule(lr){2-5}\cmidrule(lr){6-8}
Phase head & $F_1$ & Recall & Ni recall & FPR (\%) & Boundary & Ordering & Cluster \\ \midrule
Regional & 0.740 & 0.788 & 0.816 & 5.73 & 0.748 & 0.773 & 0.813 \\
Ion shortcut & 0.743 & 0.772 & 0.791 & 5.11 & 0.741 & 0.776 & 0.815 \\ \midrule
Regional (17) & 0.769 & 0.799 & 0.813 & 4.99 & 0.784 & 0.818 & 0.841 \\
No weighting (73) & 0.769 & 0.796 & 0.799 & 4.90 & 0.766 & 0.804 & 0.838 \\ \bottomrule
\end{tabular}
\end{center}
\end{minipage}

\begin{table}[tbp]\centering
\caption{Category $F_1$ on the synthetic test set. We pooled ions within each run and report the mean and population SD across runs. Unclassified ions count as misses.}
\label{tab:category_test}
\small\setlength{\tabcolsep}{4pt}
\begin{tabular}{lrrrrrr}\toprule
Category & $\beta$ & Composition cluster & Dual phase & $\gamma''$ & $\gamma'$ & L1$_2$ \\ \midrule
True ions & 22\,769 & 5\,749 & 330\,501 & 23\,543 & 273\,140 & 103\,948 \\
Mean & 0.710 & 0.674 & 0.629 & 0.691 & 0.806 & 0.529 \\
SD & 0.004 & 0.040 & 0.007 & 0.009 & 0.016 & 0.014 \\
\bottomrule\end{tabular}
\end{table}

\section{Computational measurements}\label{sec:compute}
The phase audit of the thirteen simulations with the reference model (12.56 million ions) took 126.3~s on an NVIDIA RTX~3080 (median 10.94~s per specimen, 1.51--16.28~s; peak allocation 1.27~GB; PyTorch 2.6.0, float32), of which 10.7~s were peak identification and 11.9~s network execution. On the same simulations, the final confidence and neighbor check took a median of 32~ms per specimen (7--104~ms, Intel Core i7-14700K, eight workers). Per-specimen times are medians of five runs after one warm-up and include tree construction but exclude file access. Inference with the companion, timed separately, took 7.7--97~min for the seven experimental 3D reconstructions of main figure~4 (7.2--29.5 million ions) on a Tesla V100 (peak allocation 5.0--5.5~GB). The time follows the number of processed context ions (10--68 per ion), because each 24~nm core is processed with a 16~nm halo.

\section{Experimental data}\label{si:sec:experimental}
Twenty-two reconstructions of 21 acquisitions were collected on one local electrode atom probe (LEAP~4000X~HR), and Nimonic~90 samples 6 and 7 on the laboratory-built titanium atom probe~\cite{felfer2022atom}. Nimonic~90 and Alloy~718 were measured at 36--50~K and 125~kHz with laser pulsing (50~pJ on the LEAP) or voltage pulsing (pulse fraction 20\%). Compositions, heat treatments and the settings of each run are listed in~\cite{goebel2025thesis}.

The Al--Mg--Si alloys were measured with voltage pulsing at about 45~K and 200~kHz~\cite{ortner2024preageing} and were assigned to 6060, 6005A and 6082 by their measured Cu, Mg and Si contents. CoWAlloy5~\cite{neumeier2024advanced} was measured with laser pulsing at 49~K and 125~kHz, and the NiAl-CrMo alloy~\cite{titz2024design} at 45~K and 200~kHz. The NiAl-CrMo reconstruction file does not specify the pulse mode. Al~6060 sample~4 is a further Al~6060 acquisition, and one Al reconstruction is nominally pure Al.

Nimonic~90 samples 2, 5 and 7 and Alloy~718 sample~4 were charged with deuterium and Alloy~718 sample~3 with hydrogen (1\,000~bar, 300~\textcelsius{}, more than 24~h)~\cite{goebel2025thesis}. The range files assign the 2~Da peak to H$_2^+$, so deuterium is counted as hydrogen in the enrichment ratios. Nimonic~90 sample~2 was unaged and contains no precipitates.

The Nimonic~90 example (sample~5) was reconstructed again in 3D from the detector coordinates and voltages with a field factor of 4.545 instead of the recorded 5.0 (10\% larger radius) and otherwise unchanged parameters. This author-selected revision is not an independent calibration of precipitate shape, and all outputs were recomputed with the frozen model and thresholds. Each panel of main figure~4 is an orthographic projection of the central 10~nm slab with all predicted foreground ions and at most 100\,000 sampled matrix ions. Range files are used only to color the ions. The companion also assigned the Ti--Al--V $\beta$ label to ions in other alloys (table~\ref{tab:category_real}). It has no separate category for Mg--Si needles.

The dataset comprises 24 reconstructions from 23 acquisitions (285.6 million ions). Nimonic~90 sample~3 is retained as an alternative reconstruction of the acquisition of sample~1, and Nimonic~90 sample~7 uses the range file of another acquisition.

\begin{table}[tbp]\centering
\caption{Ion counts in the full reconstructions of main figure~4. Sample numbers are in parentheses. The phase total includes six categories and unclassified ions (U). Cluster denotes the composition category. The solute-cluster head is evaluated separately.}
\label{tab:category_real}
\setlength{\tabcolsep}{3pt}
\resizebox{\linewidth}{!}{\begin{tabular}{lrrrrrrrrr}\toprule
Reconstruction & Matrix & Phase total & $\beta$ & Cluster & Dual & $\gamma''$ & $\gamma'$ & L1$_2$ & U \\ \midrule
Nimonic~90 (5) & 5685303 & 1553049 & 7 & 6 & 0 & 3947 & 1523120 & 18199 & 7770 \\
Alloy~718 (4) & 14642688 & 3615588 & 0 & 0 & 0 & 969224 & 2485870 & 440 & 160054 \\
CoWAlloy5 & 15160711 & 12431248 & 92 & 0 & 0 & 0 & 10108593 & 2059094 & 263469 \\
NiAl-CrMo & 9965985 & 6062966 & 266 & 2548317 & 3175112 & 0 & 13051 & 0 & 326220 \\
Al~6082 (1) & 28944458 & 555858 & 200 & 552614 & 0 & 0 & 8 & 0 & 3036 \\
Al~6005A (1) & 9509608 & 153499 & 266 & 151847 & 0 & 0 & 0 & 0 & 1386 \\
Al~6060 (4) & 20458787 & 255 & 33 & 147 & 0 & 0 & 0 & 0 & 75 \\
\bottomrule\end{tabular}}
\end{table}

\begin{figure}[tbp]\centering
\includegraphics{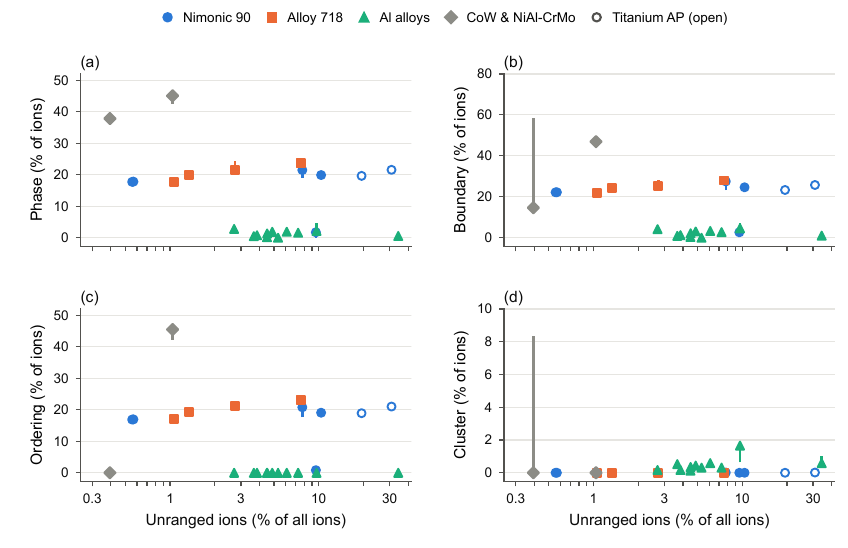}
\caption{Predicted fractions versus unranged fraction for 24 reconstructions at the recorded settings. Symbols show the reference model, vertical lines the range over three seeds. Open symbols denote the titanium atom probe.}
\label{fig:ranging}
\end{figure}

Figure~\ref{fig:ranging} shows the four predicted fractions across seeds. The reference model's ordering-to-phase fraction ratio was 0.95--1.01 in six Nimonic~90 reconstructions, four Alloy~718 reconstructions and CoWAlloy5. We excluded the unaged control and NiAl-CrMo, in which the predicted phase is Cr(Mo)-rich.

\begin{figure}[tbp]\centering
\includegraphics{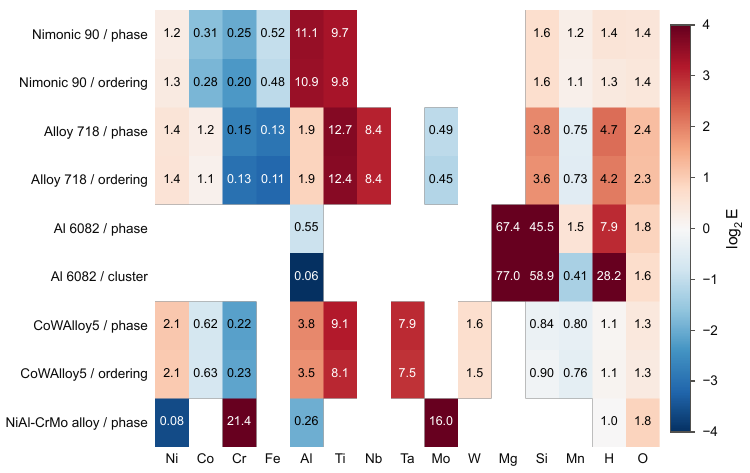}
\caption{Enrichment ratio $E$ (color: $\log_2 E$, clipped at $\pm4$) across heads marking $\ge 0.1\%$ of ions in the five reconstructions of main figure~5 (blank: absent or undefined). NiAl-CrMo rows use the deconvoluted 27~Da Al$^{+}$/$^{54}$Cr$^{2+}$ overlap.}
\label{fig:enrichment}
\end{figure}

Figure~\ref{fig:enrichment} extends main figure~5 to all three membership heads, with ratios computed from the range file by assigning molecular ions to their first listed element. The phase and ordering populations have similar chemistry. In Alloy~718 sample~4, the $\gamma'$ label gives $E_{\rm Ti}=4.6$ and $E_{\rm Al}=2.2$ and the $\gamma''$ label gives $E_{\rm Nb}=4.7$. For Mg and Si, respectively, $E$ is 50 and 60 in Al~6005A sample~1 precipitates and 46 and 40 in Al~6060 sample~4 clusters. The reference model's cluster head marks at most 0.02\% of ions in the concentrated alloys shown here. In Al~6082 this population is enriched in Mg and Si.

In the NiAl-CrMo alloy, the range file assigns 26.82--27.29~Da to Al$^{+}$, which also contains $^{54}$Cr$^{2+}$. For the predicted phase and its complement separately, the $^{54}$Cr$^{2+}$ ions were estimated from the clean $^{50}$Cr$^{2+}$, $^{52}$Cr$^{2+}$ and $^{53}$Cr$^{2+}$ ranges of the same population, scaled by the natural abundance ratio $a_{54}/(a_{50}+a_{52}+a_{53})=0.0242$, and moved from Al to Cr. This attributes 65\,233 of the 822\,468 ions at 27~Da in the predicted phase (7.9\%) and 4\,944 of 4\,900\,969 in the complement (0.1\%) to Cr, 1.2\% of the peak over the whole specimen. The phase-head enrichment ratios change from 0.277 to 0.256 for Al, the Cr ratio stays at 21.37, and all other ratios are unchanged. The same correction was applied to each head. The per-ion probabilities came from a local rerun of the reference model that reproduced the archived positive count and every per-species count of the phase, ordering and cluster heads exactly (6\,062\,966 phase ions); the boundary head differs by one ion. The figures use these corrected counts for NiAl-CrMo.

For Alloy~718 sample~4, we tested the sensitivity of $E_{\rm Al}$ to the 27~Da overlap. Using the same Cr isotope ratio and $a_{54}/(a_{56}+a_{57})=0.0623$ for Fe, we estimated that Cr and Fe together account for 9\,069 of 82\,192 ions in the predicted phase and 259\,622 of 324\,138 outside it. Subtracting these contributions from the Al counts gives $E_{\rm Al}=6.90$. This estimate assumes that the other Cr$^{2+}$ and Fe$^{2+}$ ranges contain only the assigned isotopes. We retain the range-file counts in the figures for this alloy.

\begin{figure}[tbp]\centering
\includegraphics{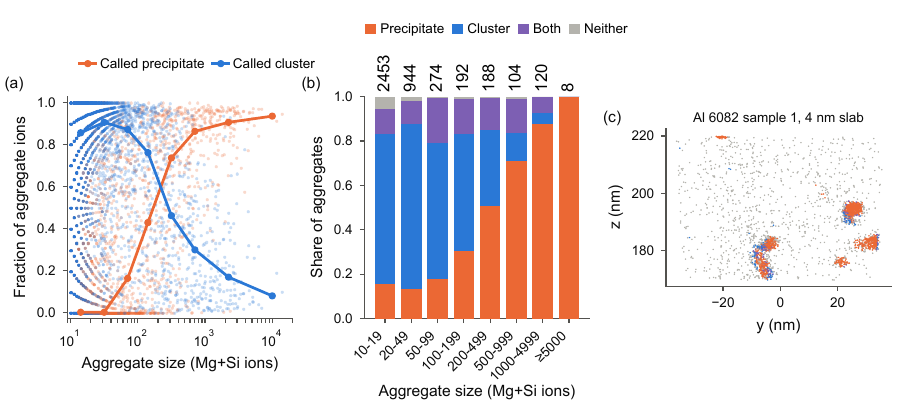}
\caption{Phase and cluster calls on Mg+Si aggregates of ten Al--Mg--Si reconstructions (reference model, raw heads): (a) fraction of each aggregate's Mg and Si ions called precipitate or cluster versus aggregate size (lines: medians per size bin), (b) fractions meeting the criterion for each output, both or neither (counts above bars), and (c) Mg and Si ions of a 4~nm slab of Al~6082 sample~1 colored by call.}
\label{fig:al_limitation}
\end{figure}

We linked ranged Mg and Si ions within 0.6~nm in ten Al--Mg--Si reconstructions, excluding nominally pure Al (figure~\ref{fig:al_limitation}). Of 4\,283 aggregates with at least ten solute ions, 3\,397 contained 10--49, 654 contained 50--499 and 232 contained at least 500. An aggregate met the criterion for a given head if that head marked at least half of its Mg and Si ions. In the seed order of table~\ref{tab:seeds}, the cluster head alone met this criterion in 69, 54 and 68\% of small aggregates and the phase head alone in 81, 78 and 80\% of large aggregates. In the intermediate group, the reference model gave 31\% phase only, 51\% cluster only, 17\% both and 1\% neither. Among the large aggregates, the median fraction of solute ions marked by the cluster head was 21\% for the same run. Aggregate size alone does not establish a phase identity.

\section{Exploratory attention intervention}\label{sec:attention}
We examined the reference model on simulated two-phase sample~1 (494\,335 ions reach the network after background removal). Before inspecting predictions, we sampled three query ions in each of four strata (phase interior, phase interface, matrix interface and matrix interior, with interface ions lying within 1~nm of the other phase). One query removed as a background event was replaced by a uniform draw from its stratum before computing any prediction. For each query and block, we selected up to eight non-self keys by high attention, by low attention, at random, or by approximate matching of true species and distance. Their attention weights were set to zero and the remaining weights renormalized in the query row or across the patch, leaving everything else unchanged. Five random and five matched realizations with no-removal controls yielded 624 interventions, which do not reproduce physical ion removal.

\begin{figure}[tbp]\centering
\includegraphics{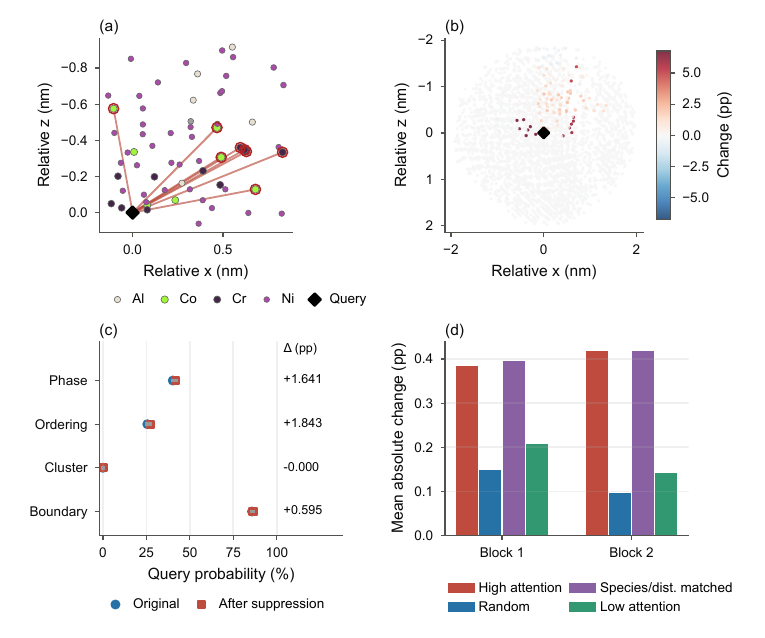}
\caption{Attention interventions for the first phase-interface query: (a) attended block-1 neighbors (marker size: attention; red rings: eight suppressed keys; lines denote attention, not bonds; $z$ increases downward), (b) phase-probability change within 2~nm, (c) response of the four query outputs, and (d) mean absolute phase-probability change across all 12 queries when suppressing eight keys.}
\label{fig:attention_causal}
\end{figure}

Across the 12 queries (figure~\ref{fig:attention_causal}), the matched control determines the interpretation. Suppressing keys matched in species and distance changed phase probability by a mean absolute 0.40 and 0.42 percentage points in blocks~1 and~2, matching whole-patch suppression of high-attention keys (0.38 and 0.42 percentage points), with 43\% and 32\% overlap between the two key selections. These data therefore do not separate attention from chemistry and distance. By contrast, random suppression changed phase probability by only 0.15 and 0.10 percentage points, low-attention suppression by 0.21 and 0.14 percentage points, and no classification of any head flipped. No-removal controls changed by at most $1.5\times10^{-4}$ percentage points. This one-specimen diagnostic neither establishes architectural necessity nor selects a model.

\section{Peak identification}\label{sec:identification}
The agreement between the peak identification and the known species is a diagnostic and is not used by the model. For monoisotopic elements such as Al, Nb and Co, no isotope multiplet is available to distinguish overlapping peaks. For each ion, the dominant identified element is compared with the true species (simulations) or with the element of the range file (experiments; a molecular range counts as its first listed element). The two agree for 98.5--98.7\% of ions with known identities on the two-phase and for 96.5--96.6\% on the three-phase simulations, where Nb is identified correctly for only 40--43\% of its ions because its charge states coincide with peaks of other elements. Between 0.7\% and 1.3\% of the simulated events are removed as background.

Table~\ref{tab:identification} summarizes the peak-identification audit across the eleven experimental Ni-alloy datasets, where overall agreement reaches 95.9--99.1\%. In Alloy~718 samples 1--3, the pattern check replaces Si$^{+}$ with Fe$^{2+}$ on the 28~Da peak, which holds 18--20\% of all events. Without the check, overall agreement in those three reconstructions falls to 78.2--78.7\% and more than 90\% of Fe ions are assigned to another element; with the check, Fe agreement rises to 98.8--100\%. For samples 1--3, the predicted phase fractions across seeds changed from 16.3--57.8\%, 15.2--41.7\% and 11.5--34.1\% to 21.6--24.3\%, 23.1--24.4\% and 17.4--19.0\%, respectively.

Mo remains assigned to another element for about 70\% of its ions, and Al agreement drops from 93--99\% to 47--50\% because $^{54}$Fe$^{2+}$ and Al$^{+}$ share the 27~Da peak that the range file assigns solely to Al. Those disagreeing Al ions lie mainly in the Fe-rich matrix: inside 1~nm voxels above the Otsu threshold of the ranged (Al+Ti+Nb) concentration, 90--94\% of Al ions agree, compared with 26--30\% elsewhere, where almost all others are assigned to Fe.

Across the ten Al--Mg--Si reconstructions, agreement with the range file was 95.4--99.4\% overall and 68.0--91.3\% for Mg. For Si, agreement was 85.0--96.2\% in nine reconstructions and zero in Al~6060 sample~2. Of the 42\,156 ions ranged as Si, the algorithm assigned 32\,457 to N$^+$ and left 9\,699 unassigned. In CoWAlloy5, agreement was 98.4\% overall, 99.2\% for Co and 88.1\% for W.

The available datasets include no 3D reconstruction that confirms whether the check preserves a genuine Si$^{+}$ peak at 28~Da. In the Al alloys that peak is ranged as AlH$^{+}$, and in CoWAlloy5 (the only range file assigning it to Si$^{+}$, at 0.04\% of ions) the pursuit already assigns the peak to Fe$^{2+}$, so the check replaces nothing. A range file is not ground truth, and peak identification does not replace ranging when compositions are required.

The pattern check is applied during training and inference. Its two limits (2\% of events and evidence for another charge state) were chosen using the reconstructions in table~\ref{tab:identification}. Alloy~718 samples 1--3 were used to develop this check. Applied to the training spectra, the check changes identification in 4 of the 1\,052 training records and in none of the 106 validation or 110 test records that determine model selection, thresholds and crop metrics. It also leaves all thirteen simulations, all 28 benchmark test specimens and the other 21 reconstructions unchanged.

\begin{table}[tbp]
\caption{Peak identification versus range file on experimental Ni-alloy reconstructions (all values in \%; Removed: background-filtered events among all or ranged ions; Agreement: ranged ions matching dominant identified element). $^{\dagger}$Alternative reconstruction; $^{\ddagger}$range file of another acquisition.}
\label{tab:identification}
\centering{\small\begin{tabular}{lrrrr}\toprule
Reconstruction & Ranged & Removed & Removed, ranged & Agreement \\ \midrule
Nimonic 90 sample 1 & 99.4 & 1.2 & 0.7 & 98.8 \\
Nimonic 90 sample 2 & 90.4 & 7.1 & 0.5 & 99.1 \\
Nimonic 90 sample 3$^{\dagger}$ & 99.4 & 1.2 & 0.7 & 98.8 \\
Nimonic 90 sample 4 & 89.6 & 9.0 & 0.9 & 97.6 \\
Nimonic 90 sample 5 & 92.2 & 5.0 & 0.7 & 98.3 \\
Nimonic 90 sample 6 & 80.6 & 8.0 & 0.2 & 96.4 \\
Nimonic 90 sample 7$^{\ddagger}$ & 69.1 & 19.2 & 0.2 & 97.0 \\
Alloy 718 sample 1 & 97.3 & 1.2 & 0.2 & 96.7 \\
Alloy 718 sample 2 & 92.5 & 6.2 & 0.7 & 95.9 \\
Alloy 718 sample 3 & 98.9 & 1.5 & 0.8 & 95.9 \\
Alloy 718 sample 4 & 98.7 & 1.8 & 0.8 & 96.3 \\
\bottomrule\end{tabular}}
\end{table}

\paragraph{Comparison with ranged input.} The mixed-input stage adds up to 102\,400 updates to the ranged control. Mean $F_1$ increased by 0.011 and 0.014 for two- and three-phase simulations, respectively (table~\ref{tab:input}). For a single pass without grid or rotation averaging, $\gamma''$ recall rose from 0.37 to 0.51. The matrix false-positive rate in the three-phase set also rose, from 0.22\% to 0.37\%, reducing precision. Table~\ref{tab:iso_ranged} gives the experimental Dice coefficients.

We resampled the synthetic spectra because the degraded records had broad peaks (0.36--0.5~Da). Mean validation scores were 0.8533 with resampling and 0.8125 with stored spectra. The synthetic validation spectra changed with the training spectra, so these scores do not isolate the effect of training. With stored spectra, the three-seed mean $F_1$ was higher on twelve of the thirteen simulations (table~\ref{tab:input}).

\begin{table}[tbp]
\caption{Three-seed mean $F_1$ ($\pm$ population SD; RTX~3080, RTX~4080~SUPER, V100 or A100) with ranged input versus without ranging using stored or resampled training spectra.}
\label{tab:input}
\centering{\small\setlength{\tabcolsep}{4pt}\begin{tabular}{lrrrr}\toprule
 & & & \multicolumn{2}{c}{Without ranging} \\
Evaluation set & $n$ & Range file & Stored spectra & Resampled spectra \\ \midrule
Two-phase simulations & 10 & 0.862 $\pm$ 0.005 & 0.876 $\pm$ 0.001 & 0.873 $\pm$ 0.003 \\
Three-phase simulations & 3 & 0.757 $\pm$ 0.010 & 0.783 $\pm$ 0.018 & 0.771 $\pm$ 0.016 \\
AtomNet ordering specimens & 8 & 0.698 $\pm$ 0.010 & 0.743 $\pm$ 0.002 & 0.747 $\pm$ 0.008 \\
HiPerClust cluster clouds & 20 & 0.955 $\pm$ 0.001 & 0.962 $\pm$ 0.000 & 0.962 $\pm$ 0.000 \\
\bottomrule\end{tabular}}
\end{table}

\begin{table}[tbp]
\caption{Three-seed mean Dice agreement with the iso-concentration reference on experimental Ni-alloy reconstructions, without and with a range file ($^{\dagger}$alternative reconstruction of sample~1; sample~2 has no precipitates).}
\label{tab:iso_ranged}
\centering{\small\begin{tabular}{lrr}\toprule
Reconstruction & No range file & Range file \\ \midrule
Nimonic 90 sample 1 & 0.87 & 0.90 \\
Nimonic 90 sample 2 & 0.03 & 0.00 \\
Nimonic 90 sample 3$^{\dagger}$ & 0.87 & 0.90 \\
Nimonic 90 sample 4 & 0.87 & 0.88 \\
Nimonic 90 sample 5 & 0.86 & 0.88 \\
Nimonic 90 sample 6 & 0.91 & 0.92 \\
Nimonic 90 sample 7 & 0.91 & 0.91 \\
Alloy 718 sample 1 & 0.88 & 0.88 \\
Alloy 718 sample 2 & 0.84 & 0.89 \\
Alloy 718 sample 3 & 0.86 & 0.87 \\
Alloy 718 sample 4 & 0.88 & 0.89 \\
\bottomrule\end{tabular}}
\end{table}

\section{Iso-concentration reference and particle separation}\label{si:sec:iso}
The iso-concentration reference, which corresponds to the volume enclosed by an iso-concentration surface~\cite{lorensen1987marching}, sums the concentration of the precipitate-forming solutes (Al and Ti for Nimonic~90; Al, Ti and Nb for Alloy~718) among ions with an assigned species on a 1~nm grid with 1~nm Gaussian delocalization. Voxels with fewer than three such ions are excluded. The iso-value follows the Otsu criterion~\cite{otsu1979threshold} on the ion-weighted voxel concentrations, and each ion takes the interpolated concentration at its position. The reference overestimates the precipitate fraction where precipitates are small (two-phase samples 8--10 and the three-phase simulations), which lowers its Dice coefficient (table~\ref{tab:iso_particles}).

For particle separation, predicted precipitate ions within 0.5~nm are linked. Ions with at least five such neighbors form particle cores, and remaining linked ions join an adjacent core~\cite{ester1996density}. Groups smaller than a 1~nm diameter sphere at the specimen's ion density are discarded, using settings fixed in advance. Because no simulation stores particle identities, we construct reference particles by applying the same grouping rule to the true precipitate ions. Matched particles require an intersection over union (IoU) of at least 0.5 (at IoU~$\geq0.25$, mean particle $F_1$ reaches 0.90), and ownership measures the fraction of ions in reference particles that fall inside the matched predicted particle. Note that the reference itself depends on the grouping rule: regrouping true ions at 0.4 and 0.7~nm, or by connected 1~nm voxels, reproduces the reference particles with mean $F_1$ values of 0.91, 0.85 and 0.69.

Summed over the thirteen specimens, the true-mask grouping produces 115 reference particles and the predicted-mask grouping produces 107 (mean over three seeds), of which 88 match one-to-one at IoU~$\geq0.5$. Across specimens, an average of 89\% of ions in reference particles are assigned to the matched particle. Under two separate criteria, 13 reference particles overlap no predicted particle at IoU~$\geq0.25$, and 3 predicted particles consist mostly (more than half) of matrix ions (summed over specimens, averaged over seeds).

Particle $F_1$ at IoU~$\geq0.5$ is at least 0.82 on seven specimens, but drops to 0.45--0.78 on two-phase samples 7, 8 and 9 and on the three three-phase simulations, where particles fragment, merge with a neighbor, or overlap their reference by less than half. Averaged over specimens and seeds, 3.1\% of reference particles were the largest overlapping partner of at least two predicted particles. Conversely, 6.8\% of predicted particles each contained more than half of the ions of at least two reference particles.

\begin{table}[tbp]
\caption{Iso-concentration Dice (true species vs.\ reference model without ranging) and three-seed particle separation on the 13 simulations (counts, one-to-one $F_1$ at IoU~$\geq0.5$, and ion ownership; RTX~3080).}
\label{tab:iso_particles}
\centering{\small\setlength{\tabcolsep}{4pt}\begin{tabular}{lrrrrrrr}\toprule
 & & \multicolumn{2}{c}{Dice} & \multicolumn{4}{c}{Particles} \\
Simulation & True (\%) & Iso & Model & True & Predicted & $F_1$ & Ownership \\ \midrule
Two-phase sample 1 & 16.0 & 0.899 & 0.928 & 8 & 8.0 & 0.917 & 0.936 \\
Two-phase sample 2 & 28.5 & 0.882 & 0.921 & 4 & 3.3 & 0.821 & 0.832 \\
Two-phase sample 3 & 9.9 & 0.912 & 0.935 & 12 & 11.3 & 0.943 & 0.948 \\
Two-phase sample 4 & 9.2 & 0.875 & 0.899 & 13 & 11.3 & 0.931 & 0.890 \\
Two-phase sample 5 & 18.0 & 0.912 & 0.944 & 7 & 7.0 & 0.952 & 0.864 \\
Two-phase sample 6 & 16.1 & 0.852 & 0.906 & 5 & 4.7 & 0.963 & 0.907 \\
Two-phase sample 7 & 5.0 & 0.768 & 0.812 & 5 & 7.0 & 0.451 & 0.921 \\
Two-phase sample 8 & 1.9 & 0.672 & 0.752 & 10 & 9.3 & 0.760 & 0.818 \\
Two-phase sample 9 & 2.5 & 0.725 & 0.777 & 13 & 13.3 & 0.532 & 0.837 \\
Two-phase sample 10 & 1.7 & 0.759 & 0.883 & 12 & 10.3 & 0.896 & 0.918 \\ \midrule
Three-phase sample 1 & 0.8 & 0.699 & 0.767 & 5 & 5.0 & 0.667 & 0.893 \\
Three-phase sample 2 & 1.0 & 0.684 & 0.781 & 9 & 6.3 & 0.649 & 0.844 \\
Three-phase sample 3 & 0.8 & 0.505 & 0.800 & 12 & 10.3 & 0.775 & 0.898 \\
\bottomrule\end{tabular}}
\end{table}

\end{document}